\documentclass[a4paper,fleqn]{cas-dc}

\usepackage{textcomp}
\usepackage{comment}
\usepackage{bm}
\usepackage{pdflscape}
\usepackage{longtable}
\usepackage{tikz}
\usetikzlibrary{shapes.geometric, arrows}
\usetikzlibrary{positioning}

\tikzstyle{process} = [rectangle, anchor=north, minimum width=3cm, minimum height=1cm, text centered, text width = 4.75cm, draw=black, fill=gray!30]
\tikzstyle{arrow} = [thick,->,>=stealth]

\usepackage{subcaption}
\usepackage{graphicx}
\usepackage[export]{adjustbox}

\usepackage[authoryear,longnamesfirst]{natbib}

\def\tsc#1{\csdef{#1}{\textsc{\lowercase{#1}}\xspace}}
\tsc{WGM}
\tsc{QE}

\begin{document}
\let\WriteBookmarks\relax
\def\floatpagepagefraction{1}
\def\textpagefraction{.001}

\shorttitle{}    

\shortauthors{J. N. Wisienski \& S. Terlizzi}  

\title [mode = title]{Evaluating the Impact of Beryllium-9 Scattering Data Uncertainties on Criticality and Point Kinetics Parameters of Fast and Epithermal Space Reactors}  

\author[1]{Jacob N. Wisienski}[orcid=0009-0009-5423-6944]
\ead{jnw5536@psu.edu}

\credit{Conceptualization, Methodology, Software, Formal analysis, Investigation, Data Curation, Writing - Original Draft, Writing - Review and Editing, Visualization}

\affiliation[1]{organization={Pennsylvania State University},
            addressline={205 Hallowell Building}, 
            city={University Park},
            postcode={16802}, 
            state={Pennsylvania},
            country={United States of America}}

\author[1]{Stefano Terlizzi}[orcid=0000-0002-2179-6963]

\cormark[1]

\ead{sbt5572@psu.edu}

\credit{Methodology, Software, Formal analysis, Investigation, Writing - Review and Editing, Supervision, Project administration, Funding acquisition}

\cortext[1]{Corresponding author}



\begin{abstract}
This study investigates the impact of Beryllium-9 (Be-9) scattering data uncertainties on the effective multiplication factor, $k_{\mathrm{eff}}$, the effective neutron generation time, $\Lambda_{\mathrm{eff}}$, and the alpha at delayed critical, $\alpha_{dc}$, in two space-relevant designs: the Kilopower Reactor Using Stirling TechnologY (KRUSTY) and the SNAP-8 Experimental Reactor (S8ER), characterized by fast and epithermal neutron spectra, respectively. Uncertainties in $k_{\mathrm{eff}}$ were evaluated using stochastic sampling and direct perturbation methods, while the uncertainties in the point kinetics parameters were evaluated using only direct perturbation. Calculations were performed at room temperature using the ENDF/B-VIII.0 and ENDF/B-VIII.1 nuclear data libraries, enabling an assessment of changes in propagated uncertainties between evaluations. Results indicate that Be-9 scattering data are not the main contributors to $k_{\mathrm{eff}}$ uncertainty in either design. However, Be-9 elastic scattering becomes one of the leading contributors to the uncertainty of the kinetics parameters among the datasets examined, ranking second for both $\Lambda_{\mathrm{eff}}$ and $\alpha_{dc}$ in KRUSTY and among the largest contributors in S8ER. Additionally, data ablation analyses indicate that the Thermal Scattering Laws (TSLs) related to beryllium can substantially influence both $\Lambda_{\mathrm{eff}}$ and $\alpha_{dc}$ in both reactor designs, although the absence of covariance information prevents a quantitative assessment of their uncertainty contributions. These findings demonstrate that the relative importance of Be-9 nuclear data depends on both the neutron energy spectrum and the reactor physics parameter considered, highlighting the need to account for kinetics-related quantities when establishing priorities for future nuclear data improvements.
\end{abstract}

\begin{highlights}

\item Be-9 nuclear data uncertainties were quantified for KRUSTY and S8ER.
\item Be-9 scattering has a limited impact on effective multiplication factor uncertainty in both reactors.
\item Be-9 elastic scattering is a leading contributor to kinetics-parameter uncertainty
\item Thermal scattering treatment of Be significantly affects point kinetics parameters.

\end{highlights}



\maketitle


\section{Introduction}
\label{sec:introduction}

Beryllium has been widely employed as a neutron reflector in space reactor designs. These include its usage within designs developed under the Systems for Nuclear Auxiliary Power (SNAP) program, and more recently the Kilowatt Reactor Using Stirling TechnologY (KRUSTY) \cite{Staub_SNAPSummary, Poston_KRUSTYDesign}. Beryllium has also seen usage in space-inspired terrestrial microreactor designs including the Microreactor Applications Research Validation and Evaluation (MARVEL) reactor  \cite{Lange_MARVELDesign}. 

The interest in beryllium for these designs is motivated by its advantageous neutronic characteristics. 
In particular, Be-9 has a higher moderating ratio than light water, owing to its lower absorption cross section \cite{Wroblewska_BePoisonReview, Moloko_BeSafari}.
Additionally, Be-9 has a relatively large neutron scattering cross section compared to graphite, which is the main alternative material for high-temperature applications \cite{Wroblewska_BePoisonReview, Moloko_BeSafari}.
Beyond its neutronic advantages, beryllium has a low density, making it an attractive choice for use in reactors to be operated in mass-restricted environments like those relevant to extraterrestrial applications. 

Despite these advantages, the use of beryllium presents several challenges. First, neutron irradiation can induce transmutation reactions that produce helium, potentially leading to embrittlement and swelling, particularly at elevated temperatures \cite{Nelson_BeUseReview, Rich_BeHeating}. Additional challenges include its high cost and toxicity \cite{Nelson_BeUseReview, Hanna_MARVELTechnoeconomic, Cooper_BeHealth}. Neutron irradiation can also lead to the production of the neutron-absorbing isotopes He-3 and Li-6 \cite{Wroblewska_BePoisonReview}.

Beyond these material-related challenges, uncertainties in the evaluated nuclear data of Be-9 can affect the accuracy of reactor physics predictions. For instance, uncertainties in the ENDF/B-VIII.0 evaluation of the Be-9 $(n,\alpha)$ and $(n,2n)$ cross sections have been reported to reach approximately 10\% and 20\%, respectively \cite{Wroblewska_BePoisonReview}. These uncertainties propagate through neutron transport calculations and contribute to uncertainties in reactor physics parameters. Quantifying their relative importance is therefore essential for assessing the predictive capabilities of reactor models and identifying nuclear data that may warrant further improvement.

Several studies have investigated the propagation of nuclear data uncertainty to reactor physics quantities of interest, highlighting the importance of beryllium's cross sections in both fusion and fission applications. 
For fusion applications, \cite{Ebiwonjumi_FNSUQ} utilized a stochastic sampling approach to analyze uncertainties propagated from nuclear data to Fusion Neutron Source (FNS) benchmarks. The authors found that beryllium's cross section uncertainties were the largest contributors to observed tritium production uncertainties \cite{Ebiwonjumi_FNSUQ}. A similar analysis was performed by \cite{Novais_FNG_HCPB} to analyze uncertainties within the Frascati Neutron Generator (FNG) Helium-Cooled Pebble Bed (HCPB) mock-up benchmark. 
The authors found that Be-9's total, elastic scattering, and $(n, 2n)$ data were the largest uncertainty contributors to the tritium production rate \cite{Novais_FNG_HCPB}. \cite{Aimetta_ARCUQ} examined the nuclear data uncertainty from Li-6's, Be-9's, F-19's, and Ni-58's cross section data from several data libraries within the Affordable Robust Compact (ARC) reactor conceptual design. The authors utilized four UQ techniques to examine uncertainties of parameters including the tritium breeding ratio and volumetric power deposition within the ARC tokamak reactor design \cite{Aimetta_ARCUQ}. 

For fission applications, \cite{Bess_HEUFSP} performed a sensitivity and Uncertainty Quantification (UQ) analysis of several Be-reflected Highly Enriched Uranium (HEU) benchmarks, and compared the results to those associated with a Fission Surface Power (FSP) design. The authors found that U-235's nuclear data dominated the uncertainty contributions to $k_\mathrm{eff}$ for the benchmarks, but for the FSP design beryllium's elastic scattering reaction became a significant uncertainty contributor.  Additionally, the authors determined that the examined benchmarks were not sensitive enough to Be's elastic scattering data to provide significant uncertainty reductions to the beryllium-induced uncertainty within the FSP model \cite{Bess_HEUFSP}.
\cite{Alhassan_BR2} investigated the influence of Be-9's cross section data alongside other nuclear data on representative models of the Belgium Reactor 2. The authors stated that the calculated uncertainty of $k_\mathrm{eff}$ from Be-9's data was large, but do not present numerical results for the isotope \cite{Alhassan_BR2}. 

Several studies have specifically investigated nuclear data sensitivities and uncertainties in KRUSTY and related reactor designs. 
\cite{Brain_NCERCEndf} performed a sensitivity analysis of $k_\mathrm{eff}$ using the ENDF/B-VIII.0 versus a beta version of the ENDF/B-VIII.1 libraries.  
\cite{Choi_KRUSTYRSD} examined the relative sensitivity of the $\beta_\mathrm{eff}$ within KRUSTY using a first-order Adjoint-Weighted Perturbation (AWP) technique. 
Similarly, \cite{Hutchinson} performed a sensitivity analysis of $k_\mathrm{eff}$ to nuclear data within a model of the Kilopower design, of which KRUSTY was the nuclear-powered demonstration. However, neither \cite{Choi_KRUSTYRSD} nor \cite{Hutchinson} propagated the evaluated sensitivities through nuclear data covariance matrices to quantify the resulting uncertainties. More recently, \cite{Maldonado_KineticSimilarity} employed the Coupled Adjoint-based Perturbation Theory for dynAmIcs and heat traNsfer (CAPTAIN) framework to quantify nuclear data uncertainty in a KRUSTY model. While this study provided total propagated uncertainties for several reactor physics parameters, contributions from individual nuclides and reaction channels were not reported.

Collectively, these studies demonstrate the potential importance of Be-9 nuclear data uncertainties in nuclear reactor analyses, while also highlighting their dependence on the reactor configuration and the quantity of interest. However, the contributions of individual Be-9 scattering reactions to the uncertainties of criticality and point kinetics parameters remain insufficiently characterized, particularly across reactor designs with different neutron energy spectra. Furthermore, the impact of transitioning from ENDF/B-VIII.0 to ENDF/B-VIII.1 on these propagated uncertainties has not been systematically assessed for the reactor configurations considered here.

This work quantifies the contribution of Be-9 scattering data to uncertainties in reactor criticality and point kinetics parameters, with the objective of assessing its relative importance for future nuclear data improvement efforts. Two space-relevant designs are considered: the Kilopower Reactor Using Stirling Technology (KRUSTY) and the SNAP-8 Experimental Reactor (S8ER) \cite{Poston_KRUSTYDesign, Staub_SNAPSummary}. These systems were selected to investigate the influence of Be-9 scattering data uncertainties in reactors characterized by fast and epithermal neutron spectra, respectively. The analysis focuses on uncertainties in the effective multiplication factor, $k_{\mathrm{eff}}$, the effective neutron generation time, $\Lambda_{\mathrm{eff}}$, and the alpha at delayed critical, $\alpha_{dc}$. By examining both criticality and kinetics parameters, this study evaluates how the relative importance of individual nuclear datasets varies with the reactor configuration and the quantity of interest.

The $k_\mathrm{eff}$ uncertainties were evaluated using two approaches: the direct perturbation method making use of the sandwich rule, and the stochastic sampling method \cite{Barone}. Both methods were used to cross-verify the results of the UQ process for $k_\mathrm{eff}$. The uncertainties of the point kinetic parameters were examined using only the direct perturbation technique due to the impractically large computational expense otherwise required to obtain results using the stochastic sampling method. In fact, we estimated that simulations employing stochastic sampling for PKE parameters would have required a total wall clock time of $\sim$37,000 computing days per dataset per reactor using one full node on Idaho National Laboratory's Teton supercomputer, thus making the study impractical. A consequence of this choice directly reflects on the main objective of this study that is to identify the leading contributors to nuclear data-induced uncertainties rather than to obtain highly precise estimates of individual contributions. Accordingly, the results are interpreted in terms of their relative magnitudes, with particular caution applied when comparing datasets whose contributions are similar. The use of forward finite differences represents a compromise between computational cost, truncation error, and the amplification of Monte Carlo statistical noise.  The uncertainties were obtained by leveraging both the ENDF/B-VIII.0 and ENDF/B-VIII.1 nuclear data libraries to assess the impact of changes in nuclear data evaluations on the propagated uncertainties and further substantiate the uncertainty rankings \cite{ENDF8.0Paper, ENDF8.1Paper}.

The contribution of this work is twofold. First, this study extends previous nuclear data uncertainty quantification analyses of KRUSTY by providing reaction- and nuclide-wise contributions to uncertainties in criticality and point kinetics parameters, complementing the total uncertainties reported in \cite{Maldonado_KineticSimilarity}. Furthermore, the impact of transitioning from ENDF/B-VIII.0 to ENDF/B-VIII.1 is evaluated in terms of propagated uncertainties, extending the analysis of \cite{Brain_NCERCEndf}. Second, this work presents the first quantification of nuclear data-induced uncertainties in $k_{\mathrm{eff}}$, $\Lambda_{\mathrm{eff}}$, and $\alpha_{dc}$for S8ER. By considering two reactor designs characterized by different neutron energy spectra and multiple quantities of interest, this study provides a broader assessment of the relative importance of Be-9 scattering data, informing nuclear data improvement priorities for both steady-state and transient reactor analyses.

The remainder of this paper is structured as follows. Section \ref{sec:methods_codes} presents the UQ methodologies, the treatment of nuclear data covariance matrices and thermal scattering data, and the WINDIGO computational framework. Section \ref{sec:numerical_results} discusses the results of the UQ procedure for KRUSTY and S8ER. Finally, Section \ref{sec:conclusions} summarizes the main findings and discusses their implications for future nuclear data evaluations.

\section{Methodology and Codes}
\label{sec:methods_codes}

The structure of this section is as follows. Section \ref{sec:uq_theory} reports the theory underlying the direct perturbation and stochastic sampling methods. Section \ref{sec:tsl_methods} presents the method employed to assess the sensitivity of the results to Thermal Scattering Laws (TSLs). Section \ref{sec:cov_considerations} discusses additional considerations regarding the covariance matrices utilized within the UQ procedures. Section \ref{sec:addition_propagation} reports the equations used to estimate the Monte Carlo (MC) standard deviation of the uncertainty. Finally, Sections \ref{sec:windigo_overview}--\ref{sec:parameter_choices} present WINDIGO and the motivation behind the choice of the output parameters, respectively.

\subsection{Uncertainty Quantification: Definitions}
\label{sec:uq_theory}

In this work, UQ is the process through which uncertainty in continuous-energy microscopic nuclear data is propagated to reactor physics quantities of interest. In particular, cross section data and 
$\bar{\nu}$-related data were investigated, where $\bar{\nu}$ denotes the average total number of neutrons produced per fission. We use the term \textit{nuclear dataset} to refer to a single cross section or the $\bar{\nu}$ data for a single nuclide. More specifically, a nuclear dataset corresponds to the data associated with a single MT number from the ENDF-6 format for nuclear data evaluations \cite{Brown_ENDF6Format}. In this work, only the magnitudes of these data were perturbed; angular and secondary energy distributions were not considered. Furthermore, we employ the term \textit{non-thermal} to refer to microscopic nuclear data that are not related to TSLs, represented by $S(\alpha, \beta)$ tables, rather than a restriction on the energy of incident neutrons.

\subsubsection{Direct Perturbation Method}
\label{sec:direct_perturbation_method}
The direct perturbation method employs first-order sensitivity coefficients to propagate uncertainties in the input nuclear data to a response quantity of interest \cite{Barone}:

\begin{equation}
    \frac{\delta_y}{y_0^2} = \vec{\mathbf{S}} \cdot \mathbf{COV} \cdot \vec{\mathbf{S}}^\mathbf{T},
    \label{eq:sandwich_rule}
\end{equation}

where $\delta_y$ denotes the variance of the output parameter \textit{y}, $y_0$ is the value of $y$ computed with unperturbed nuclear data, $\vec{\mathbf{S}}$ is the vector of relative sensitivity coefficients, $\mathbf{COV}$ denotes the relative covariance matrix for the input parameters of interest, and $\vec{\mathbf{S}}^\mathbf{T}$ is the transpose of $\vec{\mathbf{S}}$. The output standard deviation is then computed as the square root of the variance, $\delta_y$. Each uncertainty quantification calculation propagated uncertainty from only one nuclear dataset at a time. As such, the covariance matrices represented the inter-group relationships between a single MT number's data where the continuous energy range was divided into distinct energy groups. 

The relative sensitivity coefficients of a response $y$ with respect to an input cross section in group $g$, $x_g$, is defined as:

\begin{equation}
   S_{y,x_g} = \frac{x_g}{y} \frac{\partial y}{\partial x_g}.
   \label{eq:sens_coefficient_exact}
\end{equation}

These coefficients were computed using the forward finite-difference method:

\begin{equation}
    S_{y,x_g} \approx \frac{y_{g,+} - y_0}{p~ y_0}.
    \label{eq:sens_coefficient_approx}
\end{equation}

In Eq.~\ref{eq:sens_coefficient_approx}, $p$ is the relative perturbation fraction, while $y_{+,g}$ denotes the response computed with the nuclear data in group $g$ multiplied by $(1+p)$. The forward-difference approximation assumes that the response varies linearly with the nuclear data within the perturbation range. This results in a truncation error proportional to $p$ and to the second derivative of $y$ with respect to $x_g$. The forward-differencing method was chosen over the central-differencing method for computational efficiency since the latter requires approximately twice the amount of simulations as that needed by forward-differencing to propagate uncertainty \cite{Azmy_Computational}. A relative perturbation of $p = 0.10$ was used. Because each perturbation scales all nuclear data within the group uniformly, Eq.~\ref{eq:sens_coefficient_approx} does not require a representative cross section value for the group. The resulting sensitivity is therefore defined on the same group-wise basis as the relative covariance matrix. The unperturbed nuclear data were processed with FRENDY from the ENDF/B-VIII.0 and ENDF/B-VIII.1 evaluations, and the same processing was used for the perturbed data. The relative covariance matrices were obtained from SANDY as described in Section~\ref{sec:windigo_overview}. 

\subsubsection{Stochastic Sampling Method}
\label{sec:random_sampling_method}
The stochastic sampling method utilizes randomly perturbed inputs to propagate uncertainties to the output parameters. The stochastic sampling consists of the following steps. First, the relative covariance matrix for the input parameters of interest is retrieved. Second, the matrix is used to construct a probability distribution of input perturbation coefficients. Third, a stochastic sampling procedure is used to sample perturbation coefficients according to the constructed probability distribution as described in \cite{TadaPerturbation}. Fourth, the sampled perturbation coefficients are applied to the input parameters of interest to obtain sets of perturbed input files. Finally, the simulations are conducted using the perturbed input files \cite{Barone} and the propagated variance is computed as:

\begin{equation}
    \delta_y \approx \frac{1}{n-1} \sum_{i=1}^n (y_i - \bar{y})^2,
    \label{eq:rand_sample_variance}
\end{equation}

where \textit{i} is an index used to denote each output, $\bar{y}$ is the mean of the perturbed outputs, and \textit{n} is the number of samples. The construction and sampling of the perturbation coefficients within FRENDY's stochastic sampling functionality are described in \cite{TadaPerturbation}. 

\subsection{TSL Sensitivity Analysis Method}
\label{sec:tsl_methods}

The direct perturbation and stochastic sampling methodologies discussed in previous sections could not be leveraged to propagate uncertainties in TSLs data because covariances are not available in the ENDF/B-VIII.0 and ENDF/B-VIII.1 libraries \cite{ENDF8.0Paper, ENDF8.1Paper}. 

To assess the sensitivity of the TSLs on of the quantities of interest, a data ablation analysis was performed. In this analysis, two sets of calculations were performed: one with the TSL libraries enabled, and one where the TSL libraries were removed individually. Differences in the resulting parameters were used to quantify their sensitivity to the inclusion of TSL data. Although this approach does not provide an uncertainty estimate, it offers an indication of the potential importance of thermal scattering data for the reactor configurations examined.

\subsection{Considerations on the Eigenvalues of the Retrieved Covariance Matrices}
\label{sec:cov_considerations}

All covariance matrices must be Positive Semi-Definite (PSD) matrices \cite{Barone}. A real symmetric matrix is PSD if all of its eigenvalues are nonnegative \cite{Barone}. Although all covariance matrices generated using SANDY satisfied the symmetry requirement, only a small subset exhibited exclusively nonnegative eigenvalues. 

For most covariance matrices, the magnitude of the largest negative eigenvalue was substantially smaller than that of the dominant eigenvalue. Since modifying the eigenvalues alters the covariance structure and, consequently, the joint probability distribution of the nuclear data perturbations, corrections were avoided whenever possible to preserve the original covariance information. Matrices containing only small negative eigenvalues were therefore retained under the assumption that their impact on the propagated uncertainties would be negligible. However, for some covariance matrices, the magnitude of the largest negative eigenvalue was comparable to, or equal to, that of the dominant eigenvalue. Matrices whose largest negative eigenvalue satisfied $|\lambda_{\min}|/\lambda_{\max} >  \sim 10^{-3}$  were corrected to enforce positive semi-definiteness as the original covariance matrices could produce nonphysical results, including negative propagated variances, by leveraging their spectral decomposition:

\begin{equation}
    \mathbf{COV} = \mathbf{Q}~ \cdot diag(\lambda_i) ~ \cdot\mathbf{Q}^{\mathbf{T}}.
    \label{eq:spectral_base_equation}
\end{equation}

In Eq. \ref{eq:spectral_base_equation}, $\mathbf{Q}$ denotes the matrix whose columns are the eigenvectors of the covariance matrix, $\mathbf{Q}^{\mathbf{T}}$ is the transpose of $\mathbf{Q}$, and $\lambda_i$ denotes the \textit{i}-th eigenvalue of the retrieved covariance matrix \cite{Higham_CovMatrix, Cheng_CovMatrix}. To enforce being PSD, all of the negative eigenvalues were set to zero within the diagonal eigenvalue matrix to give a new diagonal eigenvalue matrix $diag(\lambda_i')$. The modified covariance matrix was then reconstructed as:

\begin{equation}
    \mathbf{COV'} = \mathbf{Q}~ \cdot diag(\lambda_i') ~ \cdot \mathbf{Q}^{\mathbf{T}},
\end{equation}

where $\lambda_i' = \max\{\lambda_i, 0\}$.
The resulting covariance matrix is PSD up to numerical precision. For example, applying the PSD-correction to the O-16 elastic scattering covariance matrices from the ENDF/B-VIII.1 library reduced $|\lambda_{\min}|/\lambda_{\max}$ from $\sim 10^0$ to $\sim 10^{-19}$. 

The impact of the PSD correction was evaluated for the ENDF/B-VIII.1 O-16 elastic scattering covariance matrix, as it presented the highest $|\lambda_{\min}|/\lambda_{\max}$ ratio. For the KRUSTY model, the propagated uncertainty in $k_{\mathrm{eff}}$ increased from approximately 130 to 242 pcm using direct perturbation. These results demonstrate that PSD corrections can substantially alter the propagated uncertainties when the original covariance matrices contain negative eigenvalues of significant magnitude. To minimize modifications to the original covariance information, such corrections were therefore applied only when necessary to avoid nonphysical uncertainty estimates.

\subsection{Monte Carlo Uncertainty Propagation}
\label{sec:addition_propagation}

In addition to the propagation of nuclear data uncertainties, Monte Carlo (MC) uncertainties were propagated. For the direct perturbation, the first-order uncertainty propagation formula given in \cite{Tsoulfanidis} was used:

\begin{equation}
    \sigma_y^2 = \sum_{j=1}^m \left[ \left( \frac{\partial y}{\partial x_j} \right)^2 \sigma_{x_j}^2 + 2 \sum_{i>j}^m \frac{\partial y}{\partial x_j} \frac{\partial y}{\partial x_i} \text{cov}(x_j, x_i) \right],
    \label{eq:mc_error_prop}
\end{equation}

where $x_j$ and $x_i$ denote the \textit{j}-th and \textit{i}-th inputs used in the calculation of output \textit{y}, $\sigma_{x_j}^2$ is the variance of $x_j$, cov($x_j, x_i$) the covariance between $x_j$ and $x_i$, $m$ the number of inputs with MC uncertainty used to calculate output $y$, and $\sigma_{y}^2$ denotes the MC variance of $y$. The outputs of the individual simulations were treated as independent. The Appendix presents the derivations of the MC uncertainties for the direct perturbation and stochastic sampling method.

Applying Eq.~\ref{eq:mc_error_prop} to Eq.~\ref{eq:sandwich_rule}, with the sensitivity coefficients given by Eq.~\ref{eq:sens_coefficient_approx}, the perturbed outputs $y_{+,g}$ and the unperturbed output $y_0$ as inputs, gives:

\begin{equation}
\begin{split}
    \sigma_{\delta_y}^2 = \sum_g^n \left[ \left( \frac{\Xi_g}{py_0}\right)^2 \left( \left( \frac{y_{g,+}}{y_0} \right)^2 \sigma_{y_0}^2 + \sigma_{y_{g,+}}^2 \right) \right. \\
    \left. + 2\sum_{i>g}^n \frac{\Xi_g \Xi_i y_{g,+} y_{i,+}}{p^2y_0^4} \sigma_{y_0}^2 \right]
\end{split}
\label{eq:dp_sigma_delta}
\end{equation}

under the assumption that the same relative perturbation $p$ was applied across all energy intervals. $\Xi$ is a condensing variable used to simplify the notation and is explained within the Appendix. The first term accounts for the uncertainty propagated by individual sensitivity coefficients, and the second for uncertainty induced by the covariance between the coefficients. The uncertainty of the propagated standard deviation is then:

\begin{equation}
    \sigma_{\sigma} = \frac{\sigma_{\delta_y}}{2 \sqrt{\delta_y}}.
    \label{eq:final_uncertainty_uncertainty_general}
\end{equation}

For the stochastic sampling method, the uncertainty of the propagated standard deviation is dominated by the finite number of samples rather than by the MC uncertainty of the individual simulations. Assuming normally distributed outputs, $(n-1)\,\delta_y/\delta_y^{\ast}$ follows a $\chi^2$ distribution with $n-1$ degrees of freedom, where $\delta_y^{\ast}$ denotes the true variance of $y$ \cite{CasellaBerger}. Since the variance of this distribution is $2(n-1)$, the uncertainty of the sample variance is $\sigma_{\delta_y} = \delta_y^{\ast}\sqrt{2/(n-1)}$. Approximating $\delta_y^{\ast}$ by $\delta_y$ and substituting into Eq.~\ref{eq:final_uncertainty_uncertainty_general} gives:

\begin{equation}
    \sigma_{\sigma} = \frac{\sqrt{\delta_y}}{\sqrt{2(n-1)}}.
    \label{eq:ss_sampling_uncertainty}
\end{equation}

Eq.~\ref{eq:ss_sampling_uncertainty} includes the contribution of the MC uncertainty of the individual simulations, which was verified to be negligible using the derivation in the Appendix. For both methods, the propagated uncertainties are reported relative to the unperturbed value, $\sqrt{\delta_y}/y_0$, with uncertainty $\sigma_\sigma/y_0$. The
Appendix provides a derivation of the standalone MC uncertainty associated with the stochastic sampling method, and assesses its contribution relative to the finite sampling uncertainty.
The MC uncertainty of $y_0$ in the normalization for the stochastic sampling method was neglected.

\subsection{WINDIGO Overview}
\label{sec:windigo_overview}

\begin{sloppypar}
The WINDIGO code was used to propagate nuclear data uncertainty through both direct and stochastic sampling methods described in Sections~\ref{sec:direct_perturbation_method}--\ref{sec:random_sampling_method}, . WINDIGO is a Python package aimed at streamlining UQ analyses with OpenMC. The current version of WINDIGO is available for download in a public GitHub repository\footnote{https://github.com/jacobwisienski86/WINDIGO}. 
\end{sloppypar}

\begin{figure*}
    \centering
        \begin{tikzpicture}[node distance=2.0cm]
    \node (step1) [process] {Step 1: Generate unperturbed ACE files with FRENDY using ENDF-6 formatted evaluations as inputs};

        \node (step2) [process, below of=step1, yshift=-0.2cm] {Step 2: Retrieve relative covariance matrix using SANDY};
        \draw [arrow] (step1) -- (step2);

        \node (step3) [process, below of=step2, yshift=-0.2cm] {Step 3: Check covariance matrix eigenvalues and correct to PSD if needed};
        \draw [arrow] (step2) -- (step3);

        \node (step41) [process, below of=step3, xshift=-3.2cm, yshift=-0.6cm] {Step 4.1: Create direct perturbation inputs and generate perturbed ACE files with FRENDY};
        \node (step42) [process, below of=step3, xshift=3.2cm, yshift=-0.6cm] {Step 4.2: Sample perturbation coefficients using the relative covariance matrix with FRENDY};
        \draw [arrow] (step3.south) -- ++(0,-0.3) -| node[pos=0.5, anchor=north east, xshift=-3pt] {\textbf{Direct Perturbation Track}} (step41.north);
        \draw [arrow] (step3.south) -- ++(0,-0.3) -| node[pos=0.5, anchor=north west, xshift=3pt] {\textbf{Stochastic Sampling Track}} (step42.north);

        \node (step51) [process, below of=step41, yshift=-0.2cm] {Step 5.1: Run simulations with perturbed ACE files};
        \draw [arrow] (step41) -- (step51);

        \node (step61) [process, below of=step51, yshift=-0.2cm] {Step 6.1: Calculate relative sensitivity coefficients};
        \draw [arrow] (step51) -- (step61);

        \node (step71) [process, below of=step61, yshift=-0.2cm] {Step 7.1: Calculate variance using relative sensitivity coefficients and relative covariance matrix};
        \draw [arrow] (step61) -- (step71);

        \node (step52) [process, below of=step42, yshift=-0.2cm] {Step 5.2: Create perturbed ACE files with the sampled coefficients};
        \draw [arrow] (step42) -- (step52);

        \node (step62) [process, below of=step52, yshift=-0.2cm] {Step 6.2: Run simulations with perturbed ACE files};
        \draw [arrow] (step52) -- (step62);

        \node (step72) [process, below of=step62, yshift=-0.2cm] {Step 7.2: Calculate sample variance as an estimate of the propagated variance};
        \draw [arrow] (step62) -- (step72);
        \end{tikzpicture}
        
    \caption{Steps in WINDIGO for the direct perturbation and stochastic sampling methodologies for UQ.}
    \label{fig:workflow_graphic}
\end{figure*}
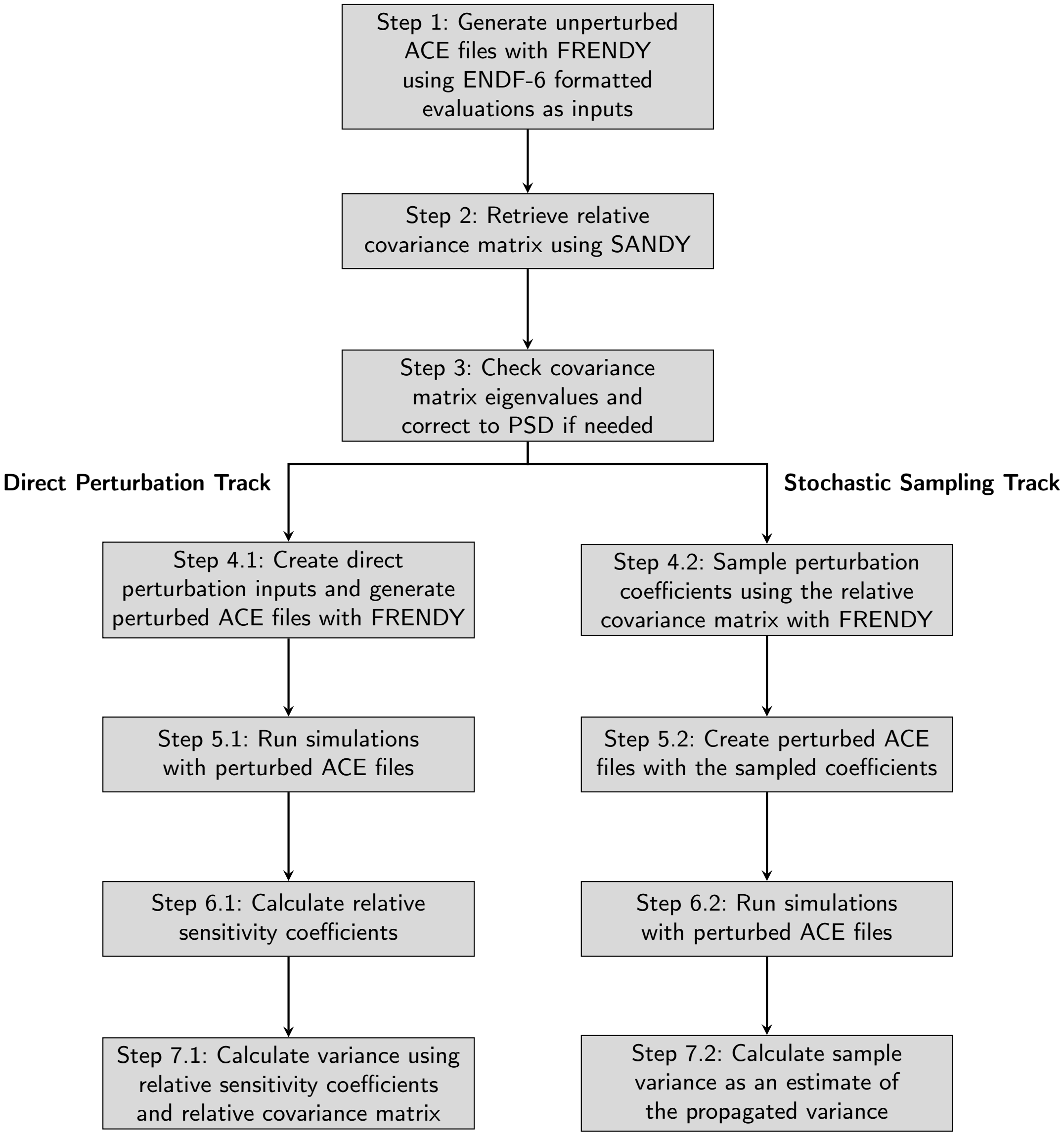

WINDIGO integrates three existing computational tools: SANDY, FRENDY, and OpenMC. SANDY is used to retrieve relative covariance matrices associated with the nuclear datasets of interest \cite{Fiorito}. FRENDY performs nuclear data processing and generates the perturbed cross-section files required by both UQ methods \cite{Tada}. For direct perturbation, FRENDY applies prescribed modifications to individual nuclear datasets within selected energy intervals. For stochastic sampling, it generates correlated perturbation coefficients based on the relative covariance matrices and uses them to produce stochastically perturbed cross-section files. OpenMC subsequently performs the neutron transport simulations using the generated nuclear data files \cite{OpenMCOriginalArticle}. WINDIGO also leverages OpenMC's nuclear data processing capabilities to prepare the corresponding cross-section library configuration files. The simulation results are then post-processed to calculate the propagated uncertainties. The overall workflows for both methods are illustrated in Figure \ref{fig:workflow_graphic}.

Although SANDY supports perturbations to nuclear data, FRENDY was used to perform direct perturbations because the perturbations produced with SANDY were not uniform across the energy groups \cite{GithubDiscussion}. 

\begin{sloppypar}
WINDIGO's direct perturbation and stochastic sampling methodology was previously verified through its application to a model of the Jezebel criticality experiment and by comparing against selected Monte-Carlo N-Particle (MCNP) results obtained through adjoint-based perturbation \cite{Wisienski_InitialResults, MCNPManual}. Results between WINDIGO's methods showed good agreement with the maximum difference between them for the propagated uncertainty corresponding to a single cross section being approximately 30 pcm \cite{Wisienski_InitialResults}. Additionally, good agreement was shown between WINDIGO and results obtained using MCNP with a maximum difference in $k_\mathrm{eff}$ of approximately 27 pcm  \cite{Wisienski_InitialResults}.
\end{sloppypar}

 \subsection{Comments on Output Parameter Choices}
 \label{sec:parameter_choices}

 $k_\mathrm{eff}$ was analyzed due to its importance in evaluating criticality conditions  and reactivity coefficients for both reactors. $\Lambda_\mathrm{eff}$ and the $\alpha_{dc}$ decay constant were chosen due to their relevance to transient analyses using the Point Kinetic Equations (PKEs). $\beta_\mathrm{eff}$ and $\Lambda_\mathrm{eff}$ were computed with the Iterated Fission Probability (IFP) method implemented in OpenMC \cite{OriginalOpenMCPKE, AlexPKEPaper}, and $\alpha_{dc}$ was calculated as \cite{Kleedtke}:

\begin{equation}
      \alpha_{dc} = -\frac{\beta_\mathrm{eff}}{\Lambda_\mathrm{eff}}
      \label{eq:rossi_alpha}.
  \end{equation}

MC uncertainties were propagated to $\alpha_{dc}$ assuming that $\beta_\mathrm{eff}$ and $\Lambda_\mathrm{eff}$ were independent.

\section{Numerical Results}
\label{sec:numerical_results}

Section \ref{sec:krusty_results} reports the results for the KRUSTY UQ analysis while Section \ref{sec:snap_results} discusses the ones for the S8ER model.

\subsection{Analysis of KRUSTY}
\label{sec:krusty_results}

The structure of the sections related to KRUSTY is as follows. Section \ref{sec:krusty_model} discusses KRUSTY and the model utilized within this work. 
Section \ref{sec:krusty_keff_results} presents the UQ results for $k_\mathrm{eff}$ along with relevant discussions.
Section \ref{sec:krusty_convergence} discusses the convergence analysis performed for the stochastic sampling method within KRUSTY.
Section \ref{sec:krusty_pke_results} presents the UQ results for the PKE parameters along with relevant discussions.
Section \ref{sec:krusty_tsl_results} gives the results for KRUSTY related to TSL datasets and associated discussions.

\subsubsection{Model Overview}
\label{sec:krusty_model}

The KRUSTY test demonstration was developed through a collaboration between the National Aeronautics and Space Administration (NASA) and the United States Department of Energy (DOE) \cite{Poston_KRUSTYDesign}. KRUSTY was the ground test demonstration of the Kilopower reactor concept, designed to produce 1--10 kW\textsubscript{e} of power for extraterrestrial applications \cite{Poston_KRUSTYDesign}. Some notable features of the KRUSTY design are a HEU U-Mo fuel annulus, eight heat pipes inserted within slots machined into the fuel annulus, and BeO radial and axial neutron reflectors \cite{Poston_KRUSTYDesign}. KRUSTY successfully underwent nuclear-powered testing in 2018 marking a major milestone in the development of advanced reactor concepts within the United States \cite{Poston_KRUSTYResults}.

\begin{figure*}
    \centering
    \begin{subfigure}[t]{0.45\textwidth}
        \includegraphics[width=\linewidth]{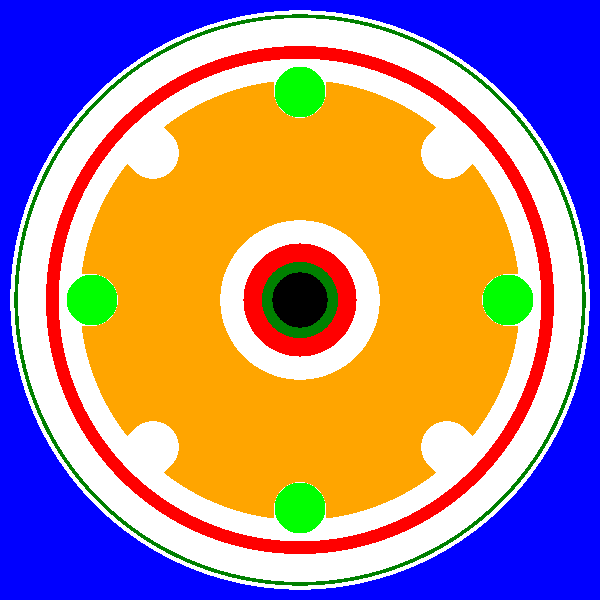}
        \caption{Radial Cross Section}
    \end{subfigure}
    \begin{subfigure}[t]{0.45\textwidth}
        \includegraphics[width=\linewidth]{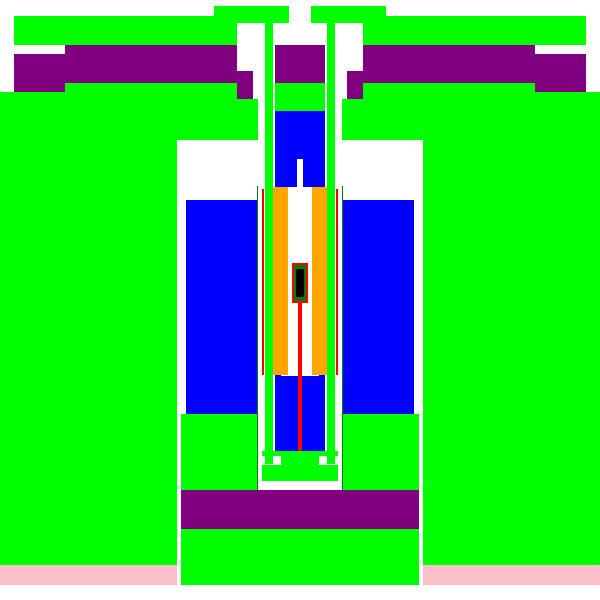}
        \caption{Axial Cross Section}
    \end{subfigure}
    
    \caption{Radial and axial cross-sectional views of the KRUSTY model geometry. The colors and their corresponding materials are: blue, BeO reflector material; orange, fuel material; green, 316SS; lime, 304SS; black, AmBe neutron source material;  red, Al; purple, B\textsubscript{4}C absorber material; and pink, 4140 steel.}
    \label{fig:krusty_geo_plots}
\end{figure*}

The OpenMC model of KRUSTY utilized within this work was developed based on information within the International Criticality Safety Benchmark Evaluation Project (ICSBEP) handbook \cite{ICSHandbook, KRUSTYEval}. In particular, out of the five configurations given for KRUSTY within the handbook, Critical Configuration 1 was chosen for this work \cite{KRUSTYEval}. This was due to this configuration being utilized to perform sensitivity analysis of Be-9's total cross section \cite{Stolte}. Differences between the Critical Configuration 1 version of KRUSTY and the version that underwent nuclear-powered testing include the absence of heat pipes and the exclusion of the ring clamps used to bind the heat pipes with the fuel annulus \cite{Poston_KRUSTYDesign, KRUSTYEval}. Plots showing the geometry for the OpenMC model of KRUSTY are given in Figure \ref{fig:krusty_geo_plots}. 

Verification of the OpenMC model against an MCNP counterpart discussed in \cite{KRUSTYEval} is given within \cite{Wisienski_InitialResults}. The unperturbed $k_\mathrm{eff}$ values of the model were 1.00025 $\pm$ 0.00002 and 0.99985 $\pm$ 0.00003 with ENDF/B-VIII.0 and ENDF/B-VIII.1 libraries, respectively.

 The UQ procedure was performed using the SCALE44 energy grid to define perturbation bounds \cite{SCALEManual}. The usage of this coarser energy grid is advantageous in that it allows for general trends in the cross section covariance data to be captured and propagated while also limiting the amount of simulations required for the direct perturbation methodology. However, using this grid comes at a cost that finer trends in the covariance data may be smoothed out when collapsing the retrieved covariance data from its default finer energy grid to the SCALE44 grid. 
 
 Four hundred samples were used within the stochastic sampling uncertainty quantification procedure. This number provided convergence of the stochastic sampling that was deemed sufficient. Proof of convergence is shown in Section \ref{sec:krusty_keff_results}. 
 The temperature of the KRUSTY model was held uniform across the geometry at 294 K, that is the closest tabulation temperature in the OpenMC-distributed cross section to the 293.6 K  used in the benchmark \cite{ICSHandbook, KRUSTYEval}.
 Each simulation of the KRUSTY model within the $k_\mathrm{eff}$ UQ procedure, including the baseline calculation using unperturbed cross section data, used 1200 total batches, 50 inactive batches, and 1 million particles per batch. This gave a stochastic standard deviation on $k_\mathrm{eff}$ of 2--3 pcm for each simulation in an attempt to limit the influence of MC stochastic uncertainty on the propagated nuclear data uncertainties.

\subsubsection{$k_\mathrm{eff}$ Results}
\label{sec:krusty_keff_results}

The six sets of nuclear data examined for the KRUSTY model included: Be-9 elastic scattering; U-235 fission; O-16 elastic scattering; U-235 $\bar{\nu}_{tot}$; U-235 radiative capture $(n, \gamma)$, and Be-9 $(n, 2n)$. These datasets were selected based on their expected importance for the system mainly based on previous studies of KRUSTY and KRUSTY-related systems rather than on a sensitivity screening \cite{Maldonado_KineticSimilarity, Hutchinson}. The selection is therefore not exhaustive.
U-235 was chosen as it is the fissile isotope with the highest concentration in KRUSTY. 
The U-235 fission and $\bar{\nu}_{tot}$ data were chosen due to their importance in representing the effects of the isotope as the primary fuel source within the system. 
U-235's $(n, \gamma)$ data was examined for the sake of completeness, as it being previously investigated for UQ studies of a KRUSTY-like system \cite{Maldonado_KineticSimilarity}. 
Be-9's elastic scattering reaction was chosen for consistency with the goals of this investigation.outlined in Section \ref{sec:introduction}.
Be-9's $(n, 2n)$ data were included because all excited states of Be-9 lie above its neutron separation energy \cite{Tilley_A8910}, so that inelastic scattering leads to the emission of a second neutron and the breakup of the nucleus. In the Be-9 evaluation, inelastic scattering is therefore represented within the $(n, 2n)$ reaction (MT 16) rather than as a separate inelastic reaction (MT 4) \cite{ENDF8.0Paper, Perkins_Be9Reevaluation}. The $(n, 2n)$ data thus also account for inelastic scattering in Be-9. Finally, O-16's elastic scattering reaction was chosen due to its impact on neutron reflection in the BeO reflector. The results for Be-9's elastic scattering and U-235's fission datasets from the ENDF/B-VIII.0 library are updated compared to their original presentation in \cite{Wisienski_InitialResults}.

The relative uncertainties in $k_\mathrm{eff}$ propagated from the six examined nuclear datasets are reported in Tables~\ref{tab:krusty_keff_80_results} and \ref{tab:krusty_keff_81_results} for the ENDF/B-VIII.0 and ENDF/B-VIII.1 libraries, respectively. For all datasets and both libraries, the direct perturbation and stochastic sampling results agree within their statistical uncertainties, with differences below 1.2 combined standard deviations.

U-235's nuclear data dominated the uncertainty contributions, with the isotope's three investigated datasets constituting the three largest contributors for both libraries. This trend is in line with the results of \cite{Bess_HEUFSP} for Be-reflected HEU systems. U-235's fission data provided the largest contribution, at 606--610 pcm for both libraries. For ENDF/B-VIII.0, U-235's $\bar{\nu}_{tot}$ data were the second-largest contributor, at 410--413 pcm, followed by U-235's $(n, \gamma)$ data at 349--352 pcm. For ENDF/B-VIII.1, the contribution of U-235's $\bar{\nu}_{tot}$ data decreased by approximately 85 pcm, to 325--328 pcm, which is comparable to the 338--352 pcm of U-235's $(n, \gamma)$ data within the statistical uncertainties.

Be-9's elastic scattering data were the fourth-largest contributor for ENDF/B-VIII.0, at 157--163 pcm, followed by Be-9's $(n, 2n)$ data at 62--65 pcm and O-16's elastic scattering data at 46--48 pcm. The contributions of both Be-9 datasets remained approximately unchanged between the two libraries. In contrast, the contribution of O-16's elastic scattering data increased approximately fivefold with ENDF/B-VIII.1, to 242--259 pcm, exceeding that of Be-9's elastic scattering data.

The O-16 elastic scattering data required particular attention. The relative covariance matrix retrieved using SANDY for the ENDF/B-VIII.1 evaluation had its largest negative eigenvalue of the same order of magnitude as its dominant eigenvalue, which necessitated the correction described in Section~\ref{sec:cov_considerations}, whereas no correction was necessary for the corresponding ENDF/B-VIII.0 matrix. The correction increased the uncertainty propagated with the direct perturbation method from approximately 130 to 242 pcm. Since both methods used the same corrected matrix, their agreement confirms the consistency of the two methods but not the validity of the covariance data. The fivefold increase in the propagated uncertainty relative to ENDF/B-VIII.0, together with the magnitude of the negative eigenvalues, suggests that the ENDF/B-VIII.1 O-16 elastic scattering covariance data, or their processing, warrant further examination.

Based on the results obtained for $k_\mathrm{eff}$'s uncertainty, we can draw the following conclusions:
\begin{itemize}
    \item Be-9's non-thermal scattering data are not the biggest contributor to the nuclear-data-induced $k_\mathrm{eff}$ uncertainty. U-235 is the isotope with the largest influence on $k_\mathrm{eff}$ uncertainty.
    \item Further examination of the ENDF/B-VIII.1 O-16 elastic scattering covariance data and their processing is recommended, given the large negative eigenvalues of the retrieved matrix and the fivefold increase in the propagated uncertainty relative to ENDF/B-VIII.0.
    \item Overall good agreement between direct and stochastic sampling method was observed for all cases.
\end{itemize}

\begin{table*}[pos=h]
    \caption{
    Relative uncertainties on $k_{eff}$, \textit{i.e.}, $\sqrt{\delta_k}/k_0$ (pcm),  for the KRUSTY model with ENDF/B-VIII.0 data.}
    \begin{tabular*}{\tblwidth}{@{}LLL@{}}
        \toprule
       \textbf{Nuclide (Cross Section)}  
       & \textbf{Direct Perturbation}  
       & \textbf{Stochastic Sampling} 
       \\
       \midrule
       
       \textbf{U-235 (n, fission)} 
       & 
       610.2
       $\pm$ 
       4.3
       & 608.2 
       $\pm$ 21.5 
       \\ 
       
       \textbf{U-235 $\mathbf{\bar{\nu}_{tot}}$} 
       & 
       413.2
       $\pm$ 
       4.3
       & 410.4 
       $\pm$ 14.5 
       \\
       
       \textbf{U-235 } $\mathbf{(n, \gamma)}$ 
       & 348.6
       $\pm$ 29.2 
       & 352.1 
       $\pm$ 12.5 
       \\ 
       
       \textbf{Be-9 (n, elastic)} 
       & 
       157.0
       $\pm$ 
       4.2 
       & 
       163.4
       $\pm$ 
       5.8 
       \\
       
       \textbf{Be-9 (n, 2n)} 
       & 65.3
       $\pm$ 13.9 
       & 62.3 
       $\pm$ 2.2 
       \\
       
        \textbf{O-16 (n, elastic)} 
        & 
        47.9
        $\pm$ 
        2.6
        & 46.3 
        $\pm$ 1.6 
        \\
       
       \bottomrule
       \end{tabular*}
       \label{tab:krusty_keff_80_results}
\end{table*}

\begin{table*}[pos=h]
    \caption{Relative uncertainties on $k_{eff}$, \textit{i.e.}, $\sqrt{\delta_k}/k_0$ (pcm), for the KRUSTY model with ENDF/B-VIII.1 data.}
    \begin{tabular*}{\tblwidth}{@{}LLL@{}}
        \toprule
       \textbf{Nuclide (Cross Section)} 
       & \textbf{Direct Perturbation} 
       & \textbf{Stochastic Sampling} 
       \\
       \midrule
       \textbf{U-235 (n, fission)} 
       & 606.1 $\pm$ 4.5 
       & 610.2 $\pm$ 21.6 
       \\ 
       \textbf{U-235} $\mathbf{(n, \gamma)}$ 
       & 337.8 $\pm$ 30.9 
       & 351.9 $\pm$ 12.5 
       \\ 
       \textbf{U-235 $\mathbf{\bar{\nu}_{tot}}$} 
       & 324.5 $\pm$ 2.7 
       & 328.2 $\pm$ 11.6 
       \\
       \textbf{O-16 (n, elastic)} 
       & 242.1 $\pm$ 17.2 
       & 258.6 $\pm$ 9.2 
       \\
       \textbf{Be-9 (n, elastic)} 
       & 155.3 $\pm$ 4.2 
       & 163.9 $\pm$ 5.8 
       \\
       \textbf{Be-9 (n, 2n)} 
       & 65.8 $\pm$ 14.7
       & 62.8 $\pm$ 2.2 
       \\
        \bottomrule
    \end{tabular*}
    \label{tab:krusty_keff_81_results}
\end{table*}

\subsubsection{Stochastic Sampling Convergence Analysis}
\label{sec:krusty_convergence}

A convergence analysis was performed to determine if the number of stochastic sampling runs was sufficient to ensure convergence of the final UQ results. The uncertainty on $k_\mathrm{eff}$ propagated from Be-9's elastic scattering and U-235's fission dataset was computed using Eq. \ref{eq:rand_sample_variance} with \textit{n} ranging from 2-400. These uncertainties were normalized with respect to the uncertainty calculated using all 400 samples. The uncertainties were then plotted as a function of sample size to enable visual assessment of the convergence of the stochastic sampling results.

\begin{figure*}
    \centering
    \begin{subfigure}[t]{0.45\textwidth}
        \includegraphics[width=\linewidth]{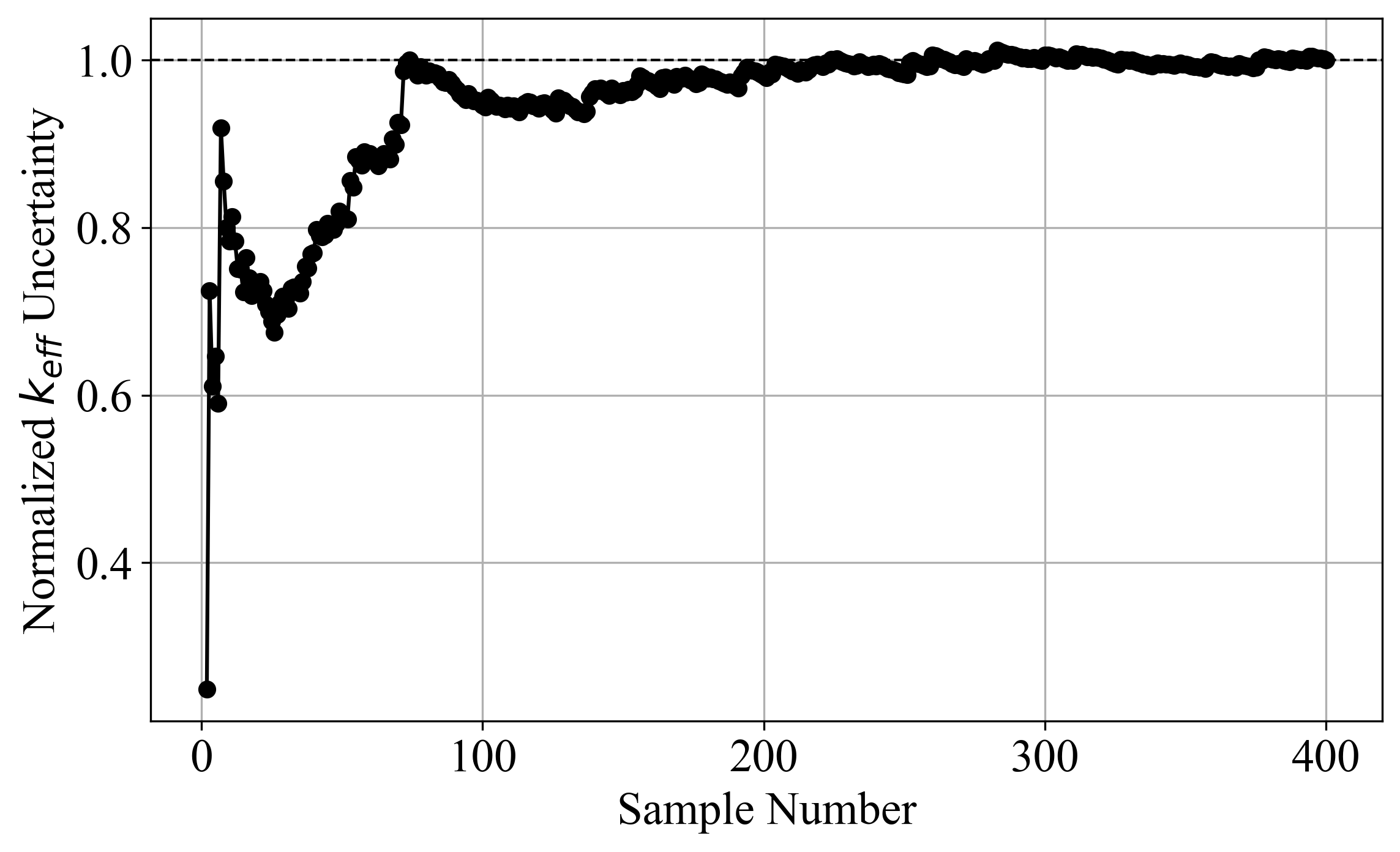}
        \caption{Be-9 Elastic Scattering}
    \end{subfigure}
    \begin{subfigure}[t]{0.45\textwidth}
        \includegraphics[width=\linewidth]{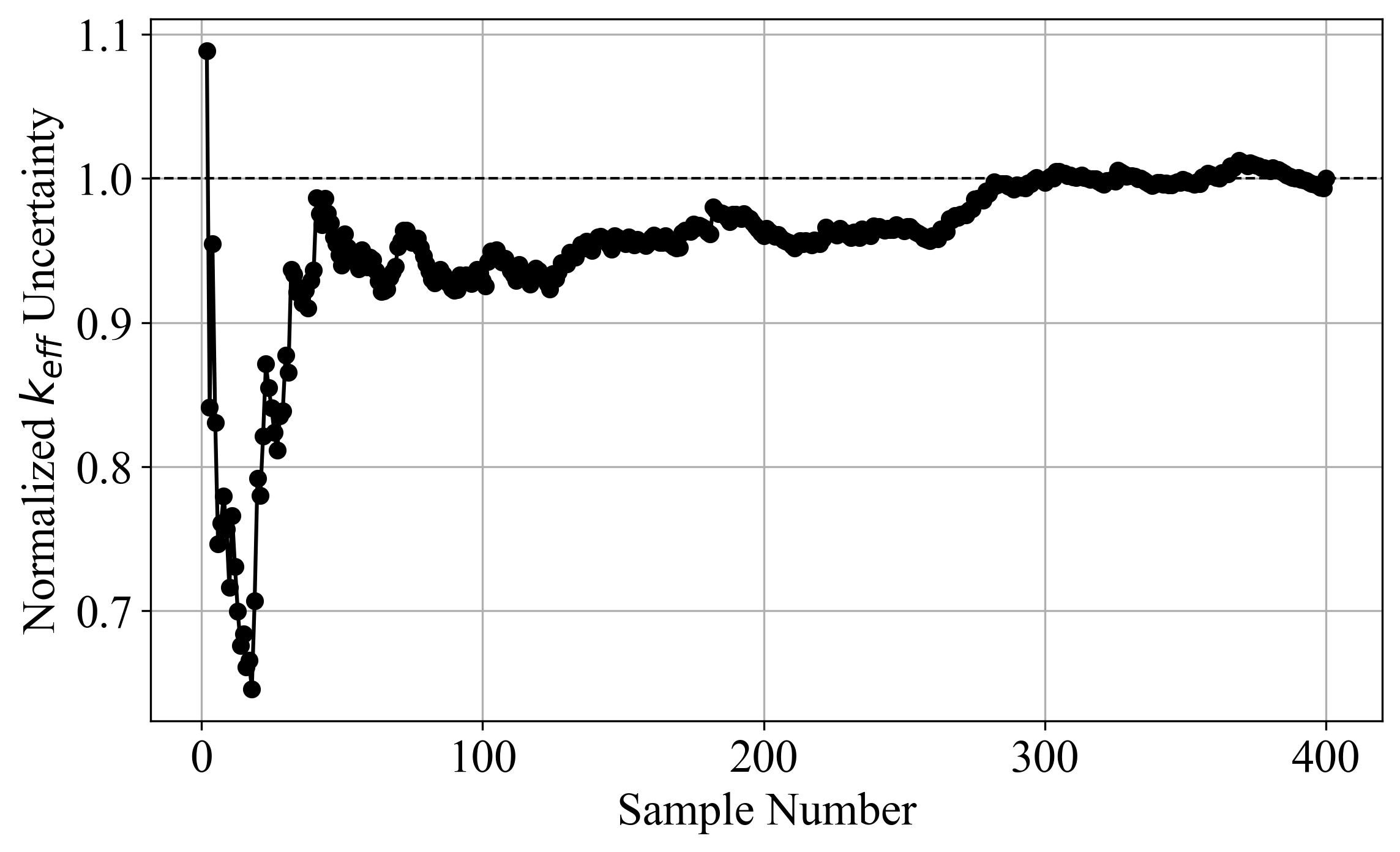}
        \caption{U-235 Fission}
    \end{subfigure}
    
    \caption{Plots showing the stochastic sampling uncertainty as a function of sample size for Be-9 elastic scattering and U-235 fission with ENDF/B-VIII.0 data.}
    \label{fig:krusty_random_sampling_convergence_plots}
\end{figure*}

Figure \ref{fig:krusty_random_sampling_convergence_plots} presents plots of the stochastic sampling uncertainties as a function of sample size. From the plots, it can be seen that the propagated uncertainties for both datasets converged with around 300 samples used. Based upon this, the usage of 400 samples for each of the stochastic sampling analyses was deemed sufficient KRUSTY. 

\subsubsection{PKE Parameter Results}
\label{sec:krusty_pke_results}

The unperturbed values of $\Lambda_\mathrm{eff}$ and $\alpha_{dc}$ for the KRUSTY model are given in Table~\ref{tab:krusty_unperturbed_pke}. From ENDF/B-VIII.0 to ENDF/B-VIII.1, $\Lambda_\mathrm{eff}$ increased by approximately 0.4\%, from 5.2074 to 5.2270 $\mu$s, and $\alpha_{dc}$ decreased accordingly.

The relative uncertainties in the PKE parameters, $\sqrt{\delta_y}/|y_0|$, are given in Tables~\ref{tab:krusty_pke_80_results} and \ref{tab:krusty_pke_81_results} for the ENDF/B-VIII.0 and ENDF/B-VIII.1 libraries, respectively. Results whose propagated uncertainty was smaller than twice its statistical uncertainty were considered not resolved from MC noise. These results are reported in parentheses and were not considered when ranking the contributions. In addition, the ENDF/B-VIII.1 O-16 elastic scattering results were excluded from the ranking, since they depend on the corrected covariance matrix discussed in Section~\ref{sec:krusty_keff_results}.

For both libraries, U-235's fission data provided the largest contribution to the uncertainty of both PKE parameters, at 1.67--1.72\%, followed by Be-9's elastic scattering data at 0.86--0.99\% and U-235's $\bar{\nu}_{tot}$ data at 0.47--0.67\%. Be-9's elastic scattering data therefore rank second for the PKE parameters, whereas they rank fourth or fifth for $k_\mathrm{eff}$. This increased importance is consistent with the role of the BeO reflector in KRUSTY, since neutrons scattered back into the core by the reflector lengthen the neutron generation time, making $\Lambda_\mathrm{eff}$ sensitive to Be-9's elastic scattering data. For most datasets, the relative uncertainties in $\alpha_{dc}$ are close to those in $\Lambda_\mathrm{eff}$, indicating that the response of $\alpha_{dc}$ is dominated by that of $\Lambda_\mathrm{eff}$.

With ENDF/B-VIII.1, O-16's elastic scattering data produced the largest uncertainties, 2.45\% for $\Lambda_\mathrm{eff}$ and 2.20\% for $\alpha_{dc}$, more than 30 times larger than those obtained with ENDF/B-VIII.0. These results are reported for completeness. If confirmed, they would make O-16's elastic scattering data the dominant contributor to the uncertainty of the PKE parameters in KRUSTY with ENDF/B-VIII.1, which reinforces the recommendation of Section~\ref{sec:krusty_keff_results} to further examine these covariance data.

Based on these results, the following conclusions can be drawn:
\begin{itemize}
    \item Be-9's elastic scattering data are the second-largest contributor to the uncertainty of both PKE parameters, after U-235's fission data, for both libraries. Be-9's elastic scattering data are therefore more important for the kinetics parameters than for $k_\mathrm{eff}$.
    \item The ENDF/B-VIII.1 O-16 elastic scattering covariance data, if confirmed, would make O-16 the dominant contributor to the uncertainty of the PKE parameters, further motivating their examination.
\end{itemize}

\begin{table*}
    \caption{Unperturbed PKE parameter values for the KRUSTY model with ENDF/B-VIII.0 and ENDF/B-VIII.1 data.}
    \begin{tabular*}{\tblwidth}{@{}LLL@{}}
    \toprule
       \textbf{Parameter}  
       & \textbf{ENDF/B-VIII.0 Value} 
       & \textbf{ENDF/B-VIII.1 Value} 
       \\
        \midrule
        
        $\Lambda_\mathrm{eff} ~ \left [\mu s \right]$ 
        & $5.2074 \pm 0.0007$ 
        & $5.2270 \pm 0.0007$ 
        \\
        
        $\alpha_{dc}$ $\left[\mu s^{-1}\right]$ 
        & $-1.3250 * 10^{-3} \pm 3.6990 \times 10^{-7}$
        & $-1.3201 * 10^{-3} \pm 3.7291 \times 10^{-7}$  
        \\
        \bottomrule
    \end{tabular*}
    \label{tab:krusty_unperturbed_pke}
\end{table*}

\begin{table*}[pos=h]
    \centering
\caption{Relative uncertainties  in the PKE parameters found for the KRUSTY model with ENDF/B-VIII.0 data. Values in parentheses were not considered in the ranking: their propagated uncertainty is smaller than twice its statistical uncertainty.}
    \begin{tabular*}{\tblwidth}{@{}LLL@{}}
    \toprule
      Nuclide (Cross Section)   & $\Lambda_\mathrm{eff}$ & $\alpha_{dc}$ \\
      \midrule

       \textbf{U-235 (n, fission)}  
       & 1.7002 
       $\pm$ 0.0231 $\%$
       & 1.7214
       $\pm$ 0.0493 $\%$
       \\

       \textbf{Be-9 (n, elastic)}  
       & 0.9605
       $\pm$ 0.0248 $\%$
       & 0.8566
       $\pm$ 0.0514 $\%$
       \\

       \textbf{U-235} $\mathbf{\bar{\nu}_{tot}}$
       & 0.4749 
       $\pm$ 0.0166 $\%$
       & 0.5624
       $\pm$ 0.0388 $\%$
       \\

       \textbf{U-235} $\mathbf{(n, \gamma)}$  
       & 0.3309
       $\pm$ 0.1607 $\%$
       & 0.4359
       $\pm$ 0.2114 $\%$
       \\

       \textbf{Be-9 (n, 2n)}  
       & (0.0934
       $\pm$ 0.0686 $\%$)
       & (0.1508
       $\pm$ 0.1463 $\%$)
       \\

       \textbf{O-16 (n, elastic)} 
       & 0.0710
       $\pm$ 0.0138 $\%$
       & 0.0575
       $\pm$ 0.0189 $\%$
       \\
       
       \bottomrule
    \end{tabular*}
    \label{tab:krusty_pke_80_results}
\end{table*}

\begin{table*}[h]
    \centering
\caption{Relative uncertainties in the PKE parameters found for the KRUSTY model with ENDF/B-VIII.1 data. Values in parentheses were not considered in the ranking: their propagated uncertainty is smaller than twice its statistical uncertainty, except for O-16 elastic scattering, which depends on a corrected covariance matrix (Section~\ref{sec:krusty_keff_results}).}
    \begin{tabular*}{\tblwidth}{@{}LLL@{}}
    \toprule
      Nuclide (Cross Section)  & $\Lambda_\mathrm{eff}$ & $\alpha_{dc}$ \\
      \midrule

       \textbf{O-16 (n, elastic)} 
       & (2.4465
       $\pm$ 0.1402 $\%$)
       & (2.2008
       $\pm$ 0.2773 $\%$)
       \\
       
       \textbf{U-235 (n, fission)}  
       & 1.6753
       $\pm$ 0.0241 $\%$
       & 1.6680
       $\pm$ 0.0496 $\%$
       \\

       \textbf{Be-9 (n, elastic)}  
       & 0.9929
       $\pm$ 0.0267 $\%$
       & 0.9145
       $\pm$ 0.0533 $\%$
       \\

       \textbf{U-235} $\mathbf{\bar{\nu}_{tot}}$
       & 0.6712
       $\pm$ 0.0027 $\%$
       & 0.5870
       $\pm$ 0.0058 $\%$
       \\

       \textbf{U-235} $\mathbf{(n, \gamma)}$  
       & 0.5203
       $\pm$ 0.2038 $\%$
       & 0.4108
       $\pm$ 0.1647 $\%$
       \\

       \textbf{Be-9 (n, 2n)}  
       & 0.2579
       $\pm$ 0.0962 $\%$
       & (0.3299
       $\pm$ 0.1913 $\%$)
       \\

       \bottomrule
    \end{tabular*}
    \label{tab:krusty_pke_81_results}
\end{table*}

\subsubsection{TSL Ablation Analysis}
\label{sec:krusty_tsl_results}

\begin{sloppypar}
The results of the data ablation analysis are presented in Tables~\ref{tab:krusty_tsl_results_endf80} and \ref{tab:krusty_tsl_results_endf81} for the ENDF/B-VIII.0 and ENDF/B-VIII.1 libraries, respectively. Each row corresponds to a calculation in which one TSL dataset, or both, were removed from the model. The columns report the resulting changes in $k_\mathrm{eff}$, in pcm, in $\Lambda_\mathrm{eff}$, in percent, and in $\alpha_{dc}$, percent. All changes are computed as:

\begin{equation}\label{eq:relative_qoi}
    \frac{y_{perturbed} - y_0}{|y_0|}
\end{equation}

In Eq.~\ref{eq:relative_qoi}, $y_{perturbed}$ is the output extracted from the file without TSLs, while $y_0$ is the baseline value obtained with all TSL datasets included. This same convention is used throughout all the TSL ablation studies.
\end{sloppypar}

The trends were the same for both libraries. $k_\mathrm{eff}$ was most sensitive to the c\textunderscore O\textunderscore in\textunderscore BeO dataset, whose removal decreased $k_\mathrm{eff}$ by 24--28 pcm, approximately four times the change caused by removing the c\textunderscore Be\textunderscore in\textunderscore BeO dataset. In contrast, the PKE parameters were most sensitive to the c\textunderscore Be\textunderscore in\textunderscore BeO dataset. Its removal increased $\Lambda_\mathrm{eff}$ by approximately 10.5\% and decreased the of $\alpha_{dc}$ by approximately 9.6\%, more than four times the magnitude of the changes caused by removing the c\textunderscore O\textunderscore in\textunderscore BeO dataset. These changes are substantially larger than the uncertainties propagated from the non-thermal nuclear data, which reflects the large model-form change introduced by replacing bound-atom scattering with a free-gas treatment.

These results indicate that the c\textunderscore Be\textunderscore in\textunderscore BeO dataset is more important than the c\textunderscore O\textunderscore in\textunderscore BeO dataset for the PKE parameters in KRUSTY-like systems, whereas the opposite holds for $k_\mathrm{eff}$. Without covariance information for these datasets, however, their contributions to the uncertainty of the parameters of interest cannot be quantified, and no definitive conclusions regarding their improvement prioritization can be drawn.

\begin{table*}[H]
    \centering
    \caption{Ablation analysis results for $k_\mathrm{eff}$, $\Lambda_\mathrm{eff}$, and $\alpha_{dc}$ using ENDF/B-VIII.0 data for KRUSTY.}
    \begin{tabular*}{\tblwidth}{@{}LLLL@{}}
    \toprule
     \textbf{Removed TSL Data} 
     & $k_\mathrm{eff}$ [$\sqrt{\delta_k}/k_0$ pcm]
     & $\Lambda_\mathrm{eff}$ [$\%$] 
     & $\alpha_{dc}$ [$\%$]
     \\
      \midrule
      c\textunderscore Be\textunderscore in\textunderscore BeO
      & -5.78 $\pm$ 0.70 
      & 10.54 $\pm$ 0.02 
      & 9.56 $\pm$ 0.04
      \\
      c\textunderscore O\textunderscore in\textunderscore BeO
      & -24.73 $\pm$ 0.71 
      & -2.30 $\pm$ 0.02 
      & -2.37 $\pm$ 0.04
      \\
      All TSL Data 
      & -30.79 $\pm$ 0.72 
      & 5.97 $\pm$ 0.02 
      & 5.66 $\pm$ 0.04
      \\
       \bottomrule
    \end{tabular*}
    \label{tab:krusty_tsl_results_endf80}
\end{table*}

\begin{table*}[H]
    \centering
    \caption{Ablation analysis results for $k_\mathrm{eff}$, $\Lambda_\mathrm{eff}$, and $\alpha_{dc}$ using ENDF/B-VIII.1 data for KRUSTY.}
    \begin{tabular*}{\tblwidth}{@{}LLLL@{}}
    \toprule
     \textbf{Removed TSL Data} 
     & $k_\mathrm{eff}$ [$\sqrt{\delta_k}/k_0$ pcm]
     & $\Lambda_\mathrm{eff}$ [$\%$] 
     & $\alpha_{dc}$ [$\%$ ]
     \\
      \midrule
      c\textunderscore Be\textunderscore in\textunderscore BeO
      & -6.84 $\pm$ 0.73
      & 10.53 $\pm$ 0.02 
      & 9.56 $\pm$ 0.04
      \\
      c\textunderscore O\textunderscore in\textunderscore BeO
      & -27.43 $\pm$ 0.73
      & -2.17 $\pm$ 0.02
      & -2.20 $\pm$ 0.04
      \\
      All TSL Data 
      & -32.19 $\pm$ 0.72 
      & 6.03 $\pm$ 0.02 
      & 5.68 $\pm$ 0.04
      \\
       \bottomrule
    \end{tabular*}
    \label{tab:krusty_tsl_results_endf81}
\end{table*}

\subsection{Analysis of S8ER}
\label{sec:snap_results}

The structure of the sections related to S8ER is as follows. Section \ref{sec:snap_model} discusses S8ER and the model utilized within this work. 
Section \ref{sec:snap_keff_results} presents the UQ results for $k_\mathrm{eff}$ along with relevant discussions.
Section \ref{sec:snap_convergence} discusses the convergence analysis performed for the stochastic sampling method within S8ER.
Section \ref{sec:snap_pke_results} presents the UQ results for the PKE parameters along with relevant discussions.
Finally, Section \ref{sec:snap_tsl_results} contains the results for the TSL ablation analysis.

\subsubsection{Model Overview}
\label{sec:snap_model}

The SNAP program originally focused on low-power reactor designs for powering satellites, such as the SNAP-2 and SNAP-10 designs \cite{Staub_SNAPSummary}. However, other applications were later explored with the SNAP-8 series of designs seeking to provide higher power outputs for space vehicles \cite{Staub_SNAPSummary}. Notable components of the SNAP-8 designs included UZrH fuel rods, a Be reflector with included control drums, and NaK coolant \cite{Staub_SNAPSummary}.

\begin{figure*}[h!]
    \centering
    \begin{subfigure}[t]{0.45\textwidth}
        \includegraphics[width=\linewidth]{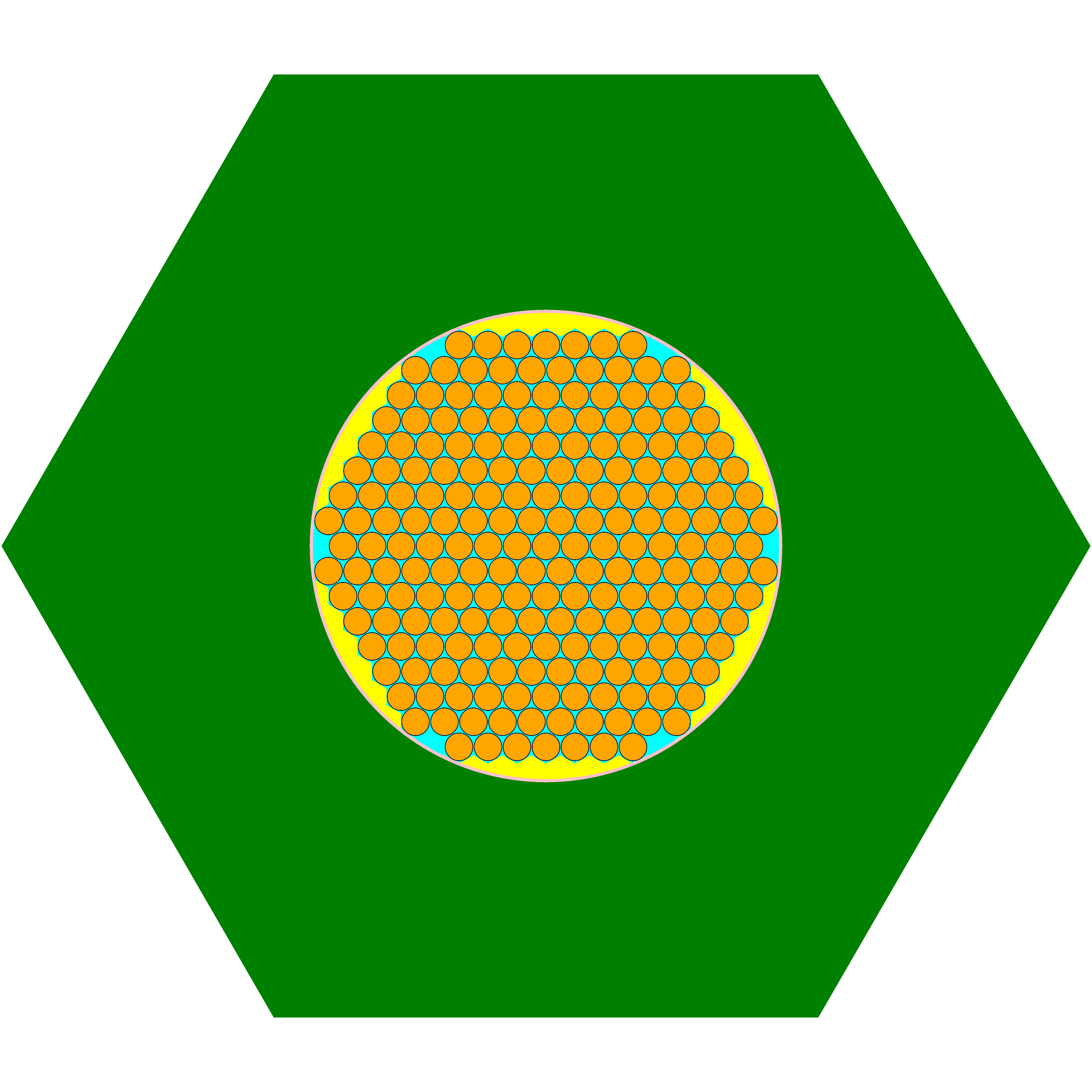}
        \caption{Radial Cross Section}
    \end{subfigure}
    \begin{subfigure}[t]{0.45\textwidth}
        \includegraphics[width=\linewidth]{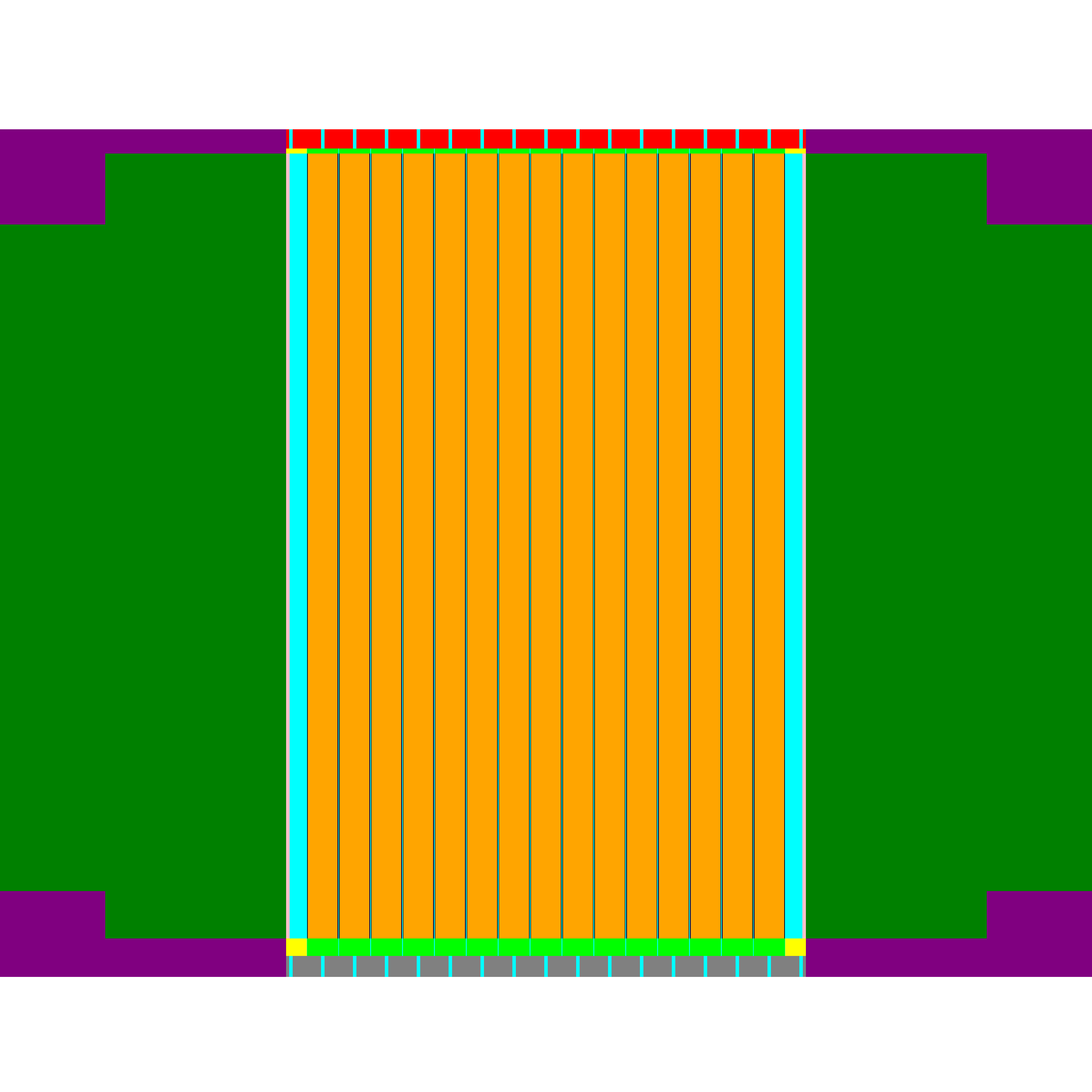}
        \caption{Axial Cross Section}
    \end{subfigure}
    \caption{Radial and axial cross-sectional views of the S8ER model geometry. The colors and their corresponding materials are: orange, UZrH fuel material; green, Be reflector material; black, cladding material; cyan, NaK coolant; pink, barrel material; yellow, reflector mix material; gray, lower grid material; red, upper grid material; purple, air; blue, ceramic material \cite{S8ERGithub}.}
    \label{fig:snap_geo_plots}
\end{figure*}

A publicly-available OpenMC model of the S8ER under wet experimental conditions developed by the Georgia Institute of Technology's Computational Reactor Engineering Research Group and the University of Wisconsin-Madison's Reactor Technology Integration Group was utilized in this work \cite{S8ERGithub}. The geometry of the S8ER OpenMC model is shown in Figure \ref{fig:snap_geo_plots}.

Each simulation of the S8ER model within the $k_\mathrm{eff}$ UQ procedure used 1750 total batches, 100 inactive batches, and 2 million particles per batch. This gave a stochastic uncertainty in $k_\mathrm{eff}$ of approximately 2 pcm for each simulation, limiting the influence of MC uncertainty on the propagated nuclear data uncertainties. The unperturbed $k_\mathrm{eff}$ was computed with 8 million particles per batch to further reduce the statistical uncertainty of the direct perturbation results. As for KRUSTY, the SCALE44 energy grid was used to define the perturbation groups, allowing a direct comparison between the results for the two reactors \cite{SCALEManual}. Four hundred samples were used in the stochastic sampling analysis, which provided sufficient convergence of the propagated uncertainties, as discussed in Section~\ref{sec:snap_convergence}. The temperature of the model was set uniformly to 294 K, consistent with the analysis of KRUSTY.

The unperturbed $k_\mathrm{eff}$ of the model was 1.06831 $\pm$ 0.00001 with ENDF/B-VIII.0 data and 1.07064 $\pm$ 0.00001 with ENDF/B-VIII.1 data, that corresponds to the S8ER configuration with maximum reactivity.

\subsubsection{$k_\mathrm{eff}$ Results}
\label{sec:snap_keff_results}

The relative uncertainties in $k_\mathrm{eff}$, $\sqrt{\delta_k}/k_{\mathrm{eff},0}$, propagated from the examined nuclear datasets are reported in Tables~\ref{tab:snap_keff_80_results} and \ref{tab:snap_keff_81_results} for the ENDF/B-VIII.0 and ENDF/B-VIII.1 libraries, respectively. As for KRUSTY, the uncertainties are expressed relative to the unperturbed $k_\mathrm{eff}$, which is important for S8ER, since its unperturbed $k_\mathrm{eff}$ differs significantly from unity. The examined datasets are the same as for KRUSTY, except that O-16 elastic scattering was replaced by H-1 elastic scattering, since hydrogen in the UZrH fuel is the main moderator in S8ER.

For both libraries, U-235's $\bar{\nu}_{tot}$ data provided the largest contribution, at 443--458 pcm for ENDF/B-VIII.0 and 420--427 pcm for ENDF/B-VIII.1. H-1's elastic scattering data were the second-largest contributor, at 187--199 pcm, followed by Be-9's elastic scattering data at 159--177 pcm. These were followed by U-235's fission data at 102--104 pcm, U-235's $(n, \gamma)$ data at 68--75 pcm, and Be-9's $(n, 2n)$ data at 45--57 pcm. Apart from the decrease of approximately 25--30 pcm in the contribution of U-235's $\bar{\nu}_{tot}$ data, the contributions were approximately unchanged between the two libraries.

Compared with KRUSTY, the contribution of U-235's fission data is approximately six times smaller, consistent with the epithermal spectrum of S8ER. The contribution of Be-9's elastic scattering data is similar in magnitude in the two reactors. However, it ranks third in S8ER, compared with fourth and fifth in KRUSTY, owing to the smaller contributions of the U-235 datasets.

The direct perturbation and stochastic sampling methods agree within their statistical uncertainties for U-235's $\bar{\nu}_{tot}$ and fission data and for Be-9's $(n, 2n)$ data. For Be-9's elastic scattering and U-235's $(n, \gamma)$ data, the direct perturbation results are approximately 9\% lower than the stochastic sampling results for both libraries, corresponding to approximately 2.1--2.5 combined standard deviations. A smaller difference of 5--6\% is observed for H-1's elastic scattering data. These differences may arise from the first-order approximation employed in direct perturbation or from other numerical effects. However, the stochastic sampling results provide the primary basis for the $k_{\mathrm{eff}}$ uncertainty comparisons, and the observed differences do not change the identification of the leading contributors.

Based upon the obtained results for the relative uncertainty in $k_\mathrm{eff}$, the following conclusions can be drawn:

\begin{itemize}
    \item Be-9's non-thermal scattering data are not the largest contributors to the relative uncertainty in $k_\mathrm{eff}$ within S8ER. U-235's $\bar{\nu}_{tot}$ data provided the largest contribution, followed by H-1's elastic scattering data, with Be-9's elastic scattering data ranking third.
    \item Between the two non-thermal Be-9 datasets examined, the $(n,2n)$ data are the smaller contributor, at 45--57 pcm, whereas Be-9's elastic scattering data contributed 159--177 pcm.
    \item The direct perturbation and stochastic sampling methods agree within their statistical uncertainties for most datasets. For Be-9's elastic scattering and U-235's $(n, \gamma)$ data, the direct perturbation results are approximately 9\% lower than the stochastic sampling results, without affecting the ranking of the contributions.
\end{itemize}

\begin{table*}[H]
    \caption{Relative uncertainties on $k_\mathrm{eff}$, \textit{i.e.}, $\sqrt{\delta_k}/k_0$ (pcm), for the S8ER model with ENDF/B-VIII.0 data.}
    \begin{tabular*}{\tblwidth}{@{}LLL@{}}
        \toprule
       \textbf{Nuclide (Cross Section)} 
       & \textbf{Direct Perturbation} 
       & \textbf{Stochastic Sampling} 
       \\
       \midrule
       \textbf{U-235} $\mathbf{\bar{\nu}_{tot}}$ 
       & 457.7 $\pm$ 1.6 
       & 442.8 $\pm$ 15.7 
       \\
       \textbf{H-1 (n, elastic)} 
       & 189.7 $\pm$ 2.5 
       & 198.6 $\pm$ 7.0 
       \\
       \textbf{Be-9 (n, elastic)} 
       & 160.8 $\pm$ 1.7 
       & 177.3 $\pm$ 6.3 
       \\
       \textbf{U-235 (n, fission)} 
       & 104.0 $\pm$ 1.5 
       & 103.1 $\pm$ 3.6 
       \\ 
       \textbf{U-235} $\mathbf{(n, \gamma)}$ 
       & 67.5 $\pm$ 1.1 
       & 74.6 $\pm$ 2.6 
       \\ 
       \textbf{Be-9 (n, 2n)} 
       & 45.0 $\pm$ 5.8 
       & 46.4 $\pm$ 1.6 
       \\
        \bottomrule
    \end{tabular*}
    \label{tab:snap_keff_80_results}
\end{table*}

\begin{table*}[H]
    \caption{Relative uncertainties on $k_\mathrm{eff}$, \textit{i.e.}, $\sqrt{\delta_k}/k_0$ (pcm), for the S8ER model with ENDF/B-VIII.1 data.}
    \begin{tabular*}{\tblwidth}{@{}LLL@{}}
        \toprule
       \textbf{Nuclide (Cross Section)} 
       & \textbf{Direct Perturbation} 
       & \textbf{Stochastic Sampling} 
       \\
       \midrule
       \textbf{U-235} $\mathbf{\bar{\nu}_{tot}}$ 
       & 427.0 $\pm$ 1.3 
       & 419.7 $\pm$ 14.9 
       \\
       \textbf{H-1 (n, elastic)} 
       & 186.5 $\pm$ 2.4 
       & 198.0 $\pm$ 7.0 
       \\
       \textbf{Be-9 (n, elastic)} 
       & 159.4 $\pm$ 1.6 
       & 175.2 $\pm$ 6.2 
       \\
       \textbf{U-235 (n, fission)} 
       & 101.8 $\pm$ 1.5 
       & 102.7 $\pm$ 3.6 
       \\ 
       \textbf{U-235} $\mathbf{(n, \gamma)}$ 
       & 67.9 $\pm$ 1.7 
       & 74.4 $\pm$ 2.6 
       \\ 
       \textbf{Be-9 (n, 2n)} 
       & 56.6 $\pm$ 6.2 
       & 46.5 $\pm$ 1.6 
       \\
        \bottomrule
    \end{tabular*}
    \label{tab:snap_keff_81_results}
\end{table*}

\subsubsection{Stochastic Sampling Convergence Analysis}
\label{sec:snap_convergence}

\begin{figure*}
    \centering
    \begin{subfigure}[t]{0.45\textwidth}
        \includegraphics[width=\linewidth]{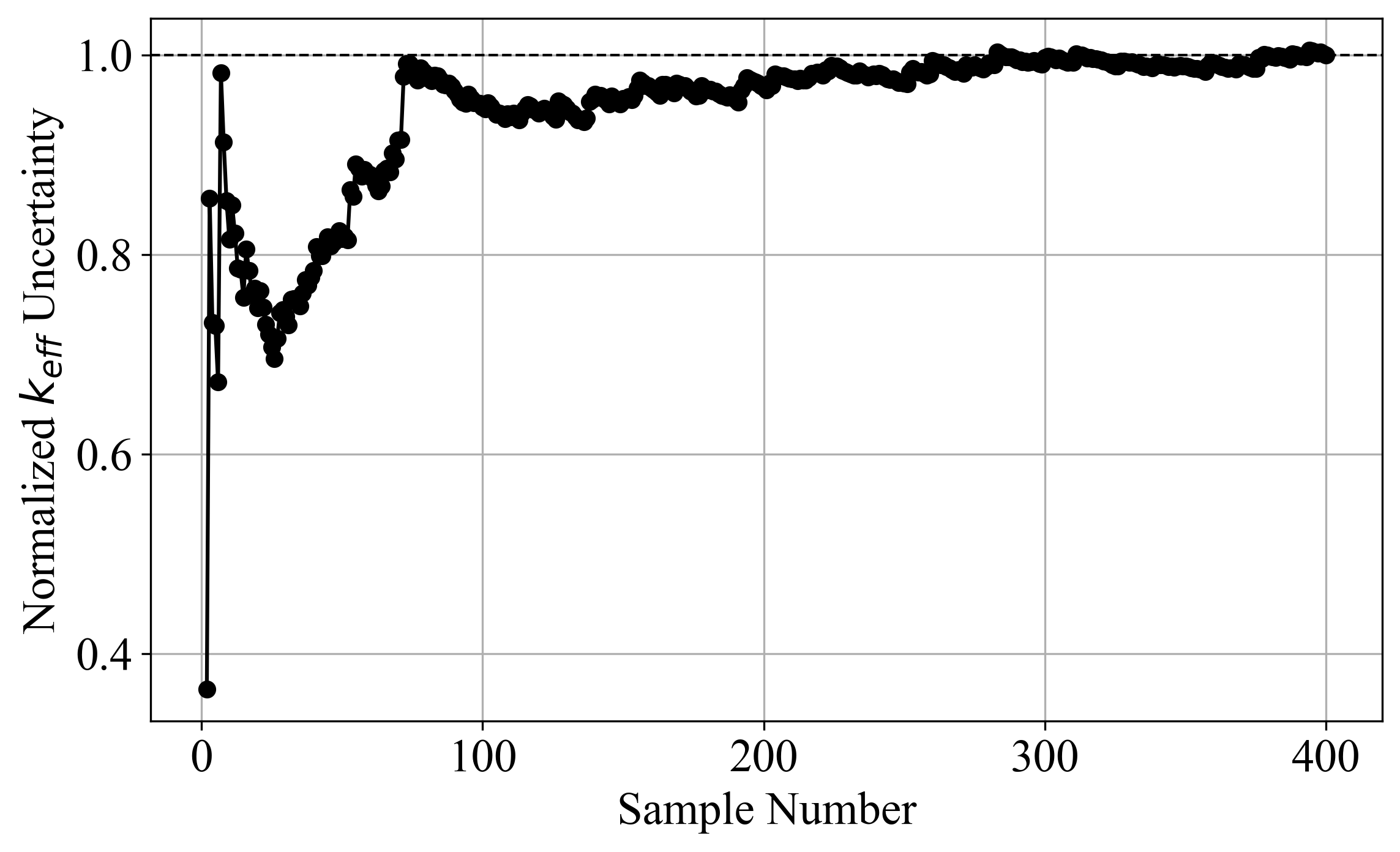}
        \caption{Be-9 Elastic Scattering}
    \end{subfigure}
    \begin{subfigure}[t]{0.45\textwidth}
        \includegraphics[width=\linewidth]{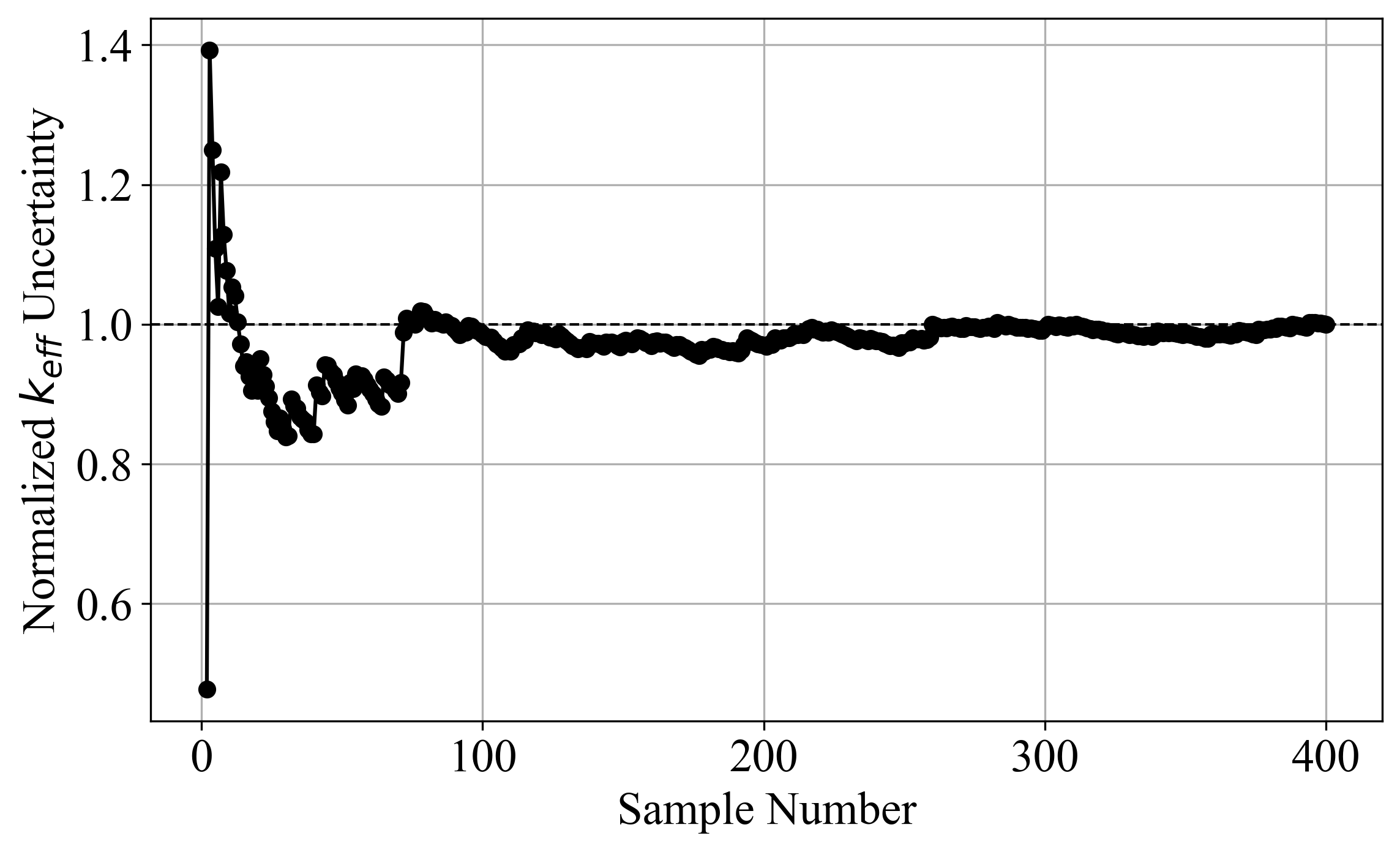}
        \caption{U-235 Fission}
    \end{subfigure}
    
    \caption{Plots showing the stochastic sampling uncertainty as a function of sample size for Be-9 elastic scattering and U-235 fission with ENDF/B-VIII.0 data.}
    \label{fig:snap_random_sampling_convergence_plots}
\end{figure*}

Similarly to KRUSTY, the convergence of the stochastic sampling uncertainties within the S8ER model was evaluated using the results from Be-9's elastic scattering and U-235's fission datasets from the ENDF/B-VIII.0 library. The normalized uncertainty with respect to the 400-run uncertainty was plotted as a function of sample size. Figure \ref{fig:snap_random_sampling_convergence_plots} presents plots of the stochastic sampling uncertainties as a function of sample size. For the Be-9 elastic scattering, convergence was observed after around 300 samples were used. For U-235 fission, convergence occurred with fewer samples at approximately 250 samples. Based upon these results, the usage of 400 samples per stochastic sampling analysis was deemed sufficient for the S8ER model.

\subsubsection{PKE Parameter Results}
\label{sec:snap_pke_results}

The unperturbed values of $\Lambda_\mathrm{eff}$ and $\alpha_{dc}$ for the S8ER model are given in Table~\ref{tab:snap_unperturbed_pke}. $\Lambda_\mathrm{eff}$ is approximately twice that of KRUSTY, consistent with the epithermal spectrum of S8ER. From ENDF/B-VIII.0 to ENDF/B-VIII.1, $\Lambda_\mathrm{eff}$ increased by approximately 0.6\%, from 10.6237 to 10.6860 $\mu$s, and $\alpha_{dc}$ changed accordingly.

The relative uncertainties in the PKE parameters, $\sqrt{\delta_y}/y_0$, are given in Tables~\ref{tab:snap_80_pke_results} and \ref{tab:snap_81_pke_results} for the ENDF/B-VIII.0 and ENDF/B-VIII.1 libraries, respectively. As for KRUSTY, results whose propagated uncertainty was smaller than twice its statistical uncertainty are reported in parentheses and were not considered when ranking the contributions. This criterion excluded the results for U-235's $(n, \gamma)$ data for both parameters and libraries, and those for Be-9's $(n, 2n)$ data except for $\Lambda_\mathrm{eff}$ with ENDF/B-VIII.0.

U-235's $\bar{\nu}_{tot}$ data provided the largest contribution to the uncertainty of $\Lambda_\mathrm{eff}$ for both libraries, at 0.49\% and 0.41\% for ENDF/B-VIII.0 and ENDF/B-VIII.1, respectively. Be-9's elastic scattering data were the second-largest contributor, at 0.38--0.39\%, closely followed by H-1's elastic scattering data at 0.36--0.38\%. For ENDF/B-VIII.0, the contributions of the two elastic scattering datasets are statistically indistinguishable. U-235's fission data contributed 0.27--0.28\%. For $\alpha_{dc}$, Be-9's elastic scattering data were the second-largest contributor with ENDF/B-VIII.0, at 0.42\%, after U-235's $\bar{\nu}_{tot}$ data at 0.50\%. With ENDF/B-VIII.1, Be-9 elastic scattering produced a slightly larger uncertainty contribution, 0.47\%, than U-235's $bar{\nu}_{tot}$ data, 0.40\%. However, given the statistical uncertainties of these estimates, the two datasets should be considered comparably important. In both cases, the difference between the two leading contributors is approximately two combined standard deviations. H-1's elastic scattering and U-235's fission data followed, at 0.31--0.37\% and 0.25--0.29\%, respectively.

Compared with KRUSTY, the relative uncertainties propagated from Be-9's elastic scattering data to the PKE parameters are approximately half as large. However, the contribution of U-235's fission cross section is reduced by a factor of approximately six, so that Be-9's elastic scattering data exceed U-235's fission cross section for both PKE parameters in S8ER. In addition, unlike KRUSTY, the relative uncertainty in $\alpha_{dc}$ propagated from Be-9's elastic scattering data is noticeably larger than that in $\Lambda_\mathrm{eff}$, indicating a non-negligible response of $\beta_\mathrm{eff}$ to these data in S8ER.

Based on these results, the following conclusions can be drawn:
\begin{itemize}
    \item The Be-9 elastic scattering cross section is among the leading contributors to both $\Lambda_\mathrm{eff}$ and $\alpha_{dc}$, with contributions comparable to those of the other dominant datasets..
    \item U-235's $\bar{\nu}_{tot}$ data provided the largest contribution to the uncertainty of $\Lambda_\mathrm{eff}$ for both libraries. Their contribution decreased with ENDF/B-VIII.1, consistent with the trend observed for $k_\mathrm{eff}$.
    \item The contributions of U-235's $(n, \gamma)$ and Be-9's $(n, 2n)$ data to the uncertainty of the PKE parameters could not be resolved from MC uncertainty, except for a small contribution of Be-9's $(n, 2n)$ data to $\Lambda_\mathrm{eff}$ with ENDF/B-VIII.0.
\end{itemize}

\begin{table*}
    \caption{Unperturbed PKE parameter values for the S8ER model with ENDF/B-VIII.0 and ENDF/B-VIII.1 data.}
    \begin{tabular*}{\tblwidth}{@{}LLL@{}}
    \toprule
       \textbf{Parameter}  
       & \textbf{ENDF/B-VIII.0 Value} 
       & \textbf{ENDF/B-VIII.1 Value} 
       \\
        \midrule
        
        $\Lambda_\mathrm{eff} ~ \left [\mu s \right]$ 
        & $10.6237 \pm 0.0005$ 
        & $10.6860 \pm 0.0005$ 
        \\

        $\alpha_{dc}$ $\left[\mu s^{-1}\right]$ 
        & $-7.3003 \times 10^{-4} \pm 1.1210 \times 10^{-7}$ 
        & $-7.2612 \times 10^{-4} \pm 1.0828 \times 10^{-7}$  
        \\
        
        \bottomrule
    \end{tabular*}
    \label{tab:snap_unperturbed_pke}
\end{table*}

\begin{table*}[H]
    \centering
    \caption{Relative uncertainties for the PKE parameters found for the S8ER model with ENDF/B-VIII.0 data. Values in parentheses were not considered within the relative improvement prioritization evaluations.}
    \begin{tabular*}{\tblwidth}{@{}LLL@{}}
    \toprule
      Nuclide (Cross Section)   & $\Lambda_\mathrm{eff}$  & $\alpha_{dc}$ \\
      \midrule
      
       \textbf{U-235} $\mathbf{\bar{\nu}_{tot}}$
       & 0.4910
       $\pm$ 0.0087 $\%$
       & 0.4991
       $\pm$ 0.0278 $\%$
       \\

       \textbf{Be-9 (n, elastic)}  
       & 0.3816  
       $\pm$ 0.0088 $\%$
       & 0.4203
       $\pm$ 0.0292 $\%$
       \\
       
       \textbf{H-1 (n, elastic)} 
       & 0.3767
       $\pm$ 0.0138 $\%$
       & 0.3668
       $\pm$ 0.0446 $\%$
       \\

       \textbf{U-235 (n, fission)}  
       & 0.2849
       $\pm$ 0.0087 $\%$
       & 0.2871
       $\pm$ 0.0269 $\%$
       \\

       \textbf{U-235} $\mathbf{(n, \gamma)}$  
       & (0.0955
       $\pm$ 0.0569 $\%$)
       & (0.1830 
       $\pm$ 0.2254 $\%$)
       \\
       
       \textbf{Be-9 (n, 2n)}  
       & 0.0299
       $\pm$ 0.0073 $\%$
       & (0.0964
       $\pm$ 0.0785 $\%$)
       \\
       
       \bottomrule
    \end{tabular*}
    \label{tab:snap_80_pke_results}
\end{table*}

\begin{table*}[H]
    \centering
    \caption{Relative uncertainties for the PKE parameters found for the S8ER model with ENDF/B-VIII.1 data. Values in parentheses were not considered within the relative improvement prioritization evaluations.}
    \begin{tabular*}{\tblwidth}{@{}LLL@{}}
    \toprule
      Nuclide (Cross Section)   & $\Lambda_\mathrm{eff}$  &  $\alpha_{dc}$  \\
      \midrule

       \textbf{U-235} $\mathbf{\bar{\nu}_{tot}}$
       & 0.4136
       $\pm$ 0.0075 $\%$
       & 0.3958 
       $\pm$ 0.0218 $\%$
       \\

       \textbf{Be-9 (n, elastic)}  
       & 0.3896
       $\pm$ 0.0095 $\%$
       & 0.4730
       $\pm$ 0.0312 $\%$
       \\

       \textbf{H-1 (n, elastic)} 
       & 0.3647
       $\pm$ 0.0146 $\%$
       & 0.3069
       $\pm$ 0.0433 $\%$
       \\

       \textbf{U-235 (n, fission)}  
       & 0.2724
       $\pm$ 0.0091 $\%$
       & 0.2460
       $\pm$ 0.0238 $\%$
       \\

       \textbf{U-235} $\mathbf{(n, \gamma)}$  
       & (0.0951
       $\pm$ 0.0596 $\%$)
       & (0.2238
       $\pm$ 0.2216 $\%$)
       \\

       \textbf{Be-9 (n, 2n)}  
       & (0.0395
       $\pm$ 0.0261 $\%$)
       & (0.1872
       $\pm$ 0.0965 $\%$)
       \\
       
       \bottomrule
    \end{tabular*}
    \label{tab:snap_81_pke_results}
\end{table*}

\subsubsection{TSL Ablation Analysis}
\label{sec:snap_tsl_results}

\begin{sloppypar}
For the S8ER model, the c\textunderscore Be, c\textunderscore H\textunderscore in\textunderscore ZrH, and c\textunderscore Zr\textunderscore in\textunderscore ZrH TSL datasets were included in all other analyses. Unlike KRUSTY, whose reflector is made of BeO, the S8ER reflector is made of Be metal, and the UZrH fuel contains hydrogen and zirconium bound in a hydride lattice. The results of the data ablation analysis are presented in Tables~\ref{tab:snap_tsl_results_endf80} and \ref{tab:snap_tsl_results_endf81} for the ENDF/B-VIII.0 and ENDF/B-VIII.1 libraries, respectively. Each row corresponds to a calculation in which one TSL dataset, or all of them, were removed from the model. The columns report the resulting changes in $k_\mathrm{eff}$, in pcm, in $\Lambda_\mathrm{eff}$, in percent, and in $\alpha_{dc}$, in percent. As for KRUSTY, all changes are computed as the value obtained without the TSL dataset minus the baseline value obtained with all TSL datasets included, and the reported uncertainties are the MC statistical uncertainties of these differences.
\end{sloppypar}

The trends were the same for both libraries. $k_\mathrm{eff}$ was by far most sensitive to the c\textunderscore H\textunderscore in\textunderscore ZrH dataset, whose removal increased $k_\mathrm{eff}$ by 863--877 pcm. This change is approximately 30 times larger than that caused by removing the c\textunderscore Be dataset, which decreased $k_\mathrm{eff}$ by 27--31 pcm, and more than 100 times larger than that caused by removing the c\textunderscore Zr\textunderscore in\textunderscore ZrH dataset, which increased $k_\mathrm{eff}$ by 5--7 pcm. In contrast, the PKE parameters were most sensitive to the c\textunderscore Be dataset. Its removal increased $\Lambda_\mathrm{eff}$ by approximately 3.1--3.2\% and decreased the $\alpha_{dc}$ by approximately 3.1--3.2\%, whereas removing either hydride dataset changed both parameters by less than 0.15\%. The effects of the individual datasets are approximately additive, with the changes obtained when removing all TSL datasets being close to the sum of the individual changes. As for KRUSTY, the changes in $k_\mathrm{eff}$ and in the PKE parameters exceed the uncertainties propagated from the non-thermal nuclear data, reflecting the large model-form change introduced by replacing bound-atom scattering with a free-gas treatment.

These results indicate that the c\textunderscore H\textunderscore in\textunderscore ZrH dataset is the most important TSL dataset for $k_\mathrm{eff}$ in S8ER-like systems, whereas the c\textunderscore Be dataset is the most important for the PKE parameters. This mirrors the results for KRUSTY, where the TSL dataset of the reflector material also had the largest influence on the PKE parameters. Without covariance information for these datasets, however, their contributions to the uncertainty of the parameters of interest cannot be quantified, and no definitive conclusions regarding their improvement prioritization can be drawn.

\begin{table*}[H]
    \centering
    \caption{Summary of the value differences for $k_\mathrm{eff}$, $\Lambda_\mathrm{eff}$, and $\alpha_{dc}$ when removing TSL data and using ENDF/B-VIII.0 data for S8ER.}
    \begin{tabular*}{\tblwidth}{@{}LLLL@{}}
    \toprule
     \textbf{Removed TSL Data} 
     & $k_\mathrm{eff}$ [$\sqrt{\delta_k}/k_0$ pcm]
     & $\Lambda_\mathrm{eff}$ [$\%$] 
     & $\alpha_{dc}$ [$\%$ ]
     \\
      \midrule
      c\textunderscore Be
      & -30.89 $\pm$ 0.58 
      & 3.19 $\pm$ 0.01 
      & 3.12 $\pm$ 0.02
      \\
      c\textunderscore H\textunderscore in\textunderscore ZrH
      & 863.31 $\pm$ 0.60 
      & 0.07 $\pm$ 0.01 
      & 0.14 $\pm$ 0.02
      \\
      c\textunderscore Zr\textunderscore in\textunderscore ZrH
      & 5.73 $\pm$ 0.59 
      & -0.04 $\pm$ 0.01 
      & -0.03 $\pm$ 0.02
      \\
      All TSL Data 
      & 845.96 $\pm$ 0.59 
      & 3.25 $\pm$ 0.01 
      & 3.20 $\pm$ 0.02
      \\
       \bottomrule
    \end{tabular*}
    \label{tab:snap_tsl_results_endf80}
\end{table*}

\begin{table*}[H]
    \centering
    \caption{Summary of the value differences for $k_\mathrm{eff}$, $\Lambda_\mathrm{eff}$, and $\alpha_{dc}$ when removing TSL data and using ENDF/B-VIII.1 data for S8ER.}
    \begin{tabular*}{\tblwidth}{@{}LLLL@{}}
    \toprule
     \textbf{Removed TSL Data} 
     & $k_\mathrm{eff}$ [$\sqrt{\delta_k}/k_0$ pcm]
     & $\Lambda_\mathrm{eff}$ [\%] 
     & $\alpha_{dc}$ [$\%$]
     \\
      \midrule
      c\textunderscore Be
      & -27.71 $\pm$ 0.61 
      & 3.13 $\pm$ 0.01 
      & 3.01 $\pm$ 0.02
      \\
      c\textunderscore H\textunderscore in\textunderscore ZrH
      & 876.55 $\pm$ 0.61 
      & 0.03 $\pm$ 0.01 
      & 0.04 $\pm$ 0.02
      \\
      c\textunderscore Zr\textunderscore in\textunderscore ZrH
      & 6.24 $\pm$ 0.60 
      & -0.06 $\pm$ 0.01 
      & -0.05 $\pm$ 0.02
      \\
      All TSL Data 
      & 861.90 $\pm$ 0.59 
      & 3.14 $\pm$ 0.01 
      & 3.06 $\pm$ 0.02
      \\
       \bottomrule
    \end{tabular*}
    \label{tab:snap_tsl_results_endf81}
\end{table*}

\section{Conclusions and Future Work}
\label{sec:conclusions}

A UQ analysis was performed to evaluate whether improvements to Be-9's scattering data should be prioritized to reduce the nuclear data-induced uncertainty of space-relevant reactor designs. The KRUSTY and S8ER designs, characterized by fast and epithermal neutron spectra, respectively, were analyzed. The analysis was performed with WINDIGO, which integrates three open-source codes to streamline UQ based on microscopic nuclear data. The direct perturbation and stochastic sampling methods agreed within their statistical uncertainties for all datasets in KRUSTY. In S8ER, the direct perturbation results for Be-9's elastic scattering and U-235's $(n, \gamma)$ data were approximately 9\% lower than the stochastic sampling results, without affecting the ranking of the contributions.

With regard to the relative uncertainty in $k_\mathrm{eff}$, Be-9's scattering data are not the dominant contributors in either design. Be-9's elastic scattering data contributed approximately 155--165 pcm in KRUSTY and 160--180 pcm in S8ER. Among the datasets examined in this work, those exceeding this contribution are U-235's fission, $(n, \gamma)$, and $\bar{\nu}_{tot}$ data for KRUSTY, and U-235's $\bar{\nu}_{tot}$ and H-1's elastic scattering data for S8ER. These results suggest that, for criticality safety applications, improvements to these datasets may provide greater reductions in $k_{\mathrm{eff}}$ uncertainty than improvements to Be-9 elastic scattering data. These rankings are relative to the subset of nuclear datasets examined in this work and do not constitute a complete ranking. With ENDF/B-VIII.1, O-16's elastic scattering data also exceeded the contribution of Be-9's elastic scattering data in KRUSTY. However, this result depends on a covariance matrix that required a correction to enforce positive semi-definiteness, and further examination of the ENDF/B-VIII.1 O-16 elastic scattering covariance data and their processing is recommended.

For the PKE parameters, Be-9's elastic scattering data are comparatively more important than for $k_\mathrm{eff}$. In KRUSTY, they were the second-largest contributor to the uncertainty of both $\Lambda_\mathrm{eff}$ and $\alpha_{dc}$, after U-235's fission data, for both libraries. In S8ER, they exceeded U-235's fission data for both parameters. They ranked second for $\Lambda_\mathrm{eff}$, after U-235's $\bar{\nu}_{tot}$ data, and second or first for $\alpha_{dc}$, depending on the library, with the leading contributors separated by approximately two combined standard deviations. These results indicate that kinetics-related quantities should be considered when establishing priorities for improving Be-9's nuclear data. More generally, the results demonstrate that the relative importance of nuclear data depends strongly on the reactor physics parameter of interest. Consequently, prioritization based exclusively on $k_{\mathrm{eff}}$ uncertainty may overlook datasets that contribute substantially to the uncertainties of kinetics-related quantities. In addition, if the ENDF/B-VIII.1 O-16 elastic scattering covariance data are confirmed, O-16 would be the dominant contributor to the uncertainty of the PKE parameters in KRUSTY.

Regarding the TSL datasets, $k_\mathrm{eff}$ was comparatively insensitive to the beryllium-related TSL datasets in both reactors, being most sensitive to c\textunderscore O\textunderscore in\textunderscore BeO in KRUSTY and to c\textunderscore H\textunderscore in\textunderscore ZrH in S8ER. In contrast, the PKE parameters were most sensitive to the beryllium-related TSL datasets in both reactors. These results indicate that covariance data for the beryllium-related TSL datasets would be particularly valuable for quantifying the uncertainty of the PKE parameters in beryllium-reflected systems. Definitive conclusions regarding their uncertainty contributions cannot be drawn without such data.

The contributions of Be-9's $(n, 2n)$ data, which also account for inelastic scattering in Be-9, to the uncertainty of the PKE parameters could not be resolved from MC uncertainty in most cases. The response of the PKE parameters to these data is small compared with the MC uncertainty of the individual simulations. Future work should improve the resolution of these contributions by increasing the number of particles and active batches, or by refining the perturbation groups above the reaction's threshold energy.

While this work provides a systematic assessment of the contributions of Be-9 scattering data to the uncertainty of criticality and point kinetics parameters across space-relevant reactor designs with fast and epithermal neutron spectra, several limitations of the present analysis should be noted. First, only the magnitudes of cross section and $\bar{\nu}$ data were perturbed. Uncertainties in angular and secondary energy distributions, which may be relevant for Be-9 elastic scattering in reflector-dominated systems, were not propagated. Second, the uncertainty propagation did not include uncertainties in the thermal scattering laws, $S(\alpha,\beta)$, which were treated as fixed inputs. Consequently, the reported elastic scattering contributions do not account for uncertainties associated with bound-atom scattering. Third, each nuclear dataset was propagated independently, neglecting cross-reaction correlations.

One area of future work is the extension of the stochastic sampling UQ methodology utilized in this work to multiphysics calculations. Current plans for this extension encompass using Cardinal to couple OpenMC neutronics models with thermal models developed within the Multiphysics Object-Oriented Simulation Environment (MOOSE) \cite{Novak_Cardinal, Harbour_MOOSE}. Improved investigations into the uncertainty propagated by TSL data using future ENDF-released covariance data are also planned. Additionally, investigations into the nuclear data uncertainties within KRUSTY and S8ER at temperatures other than room temperature are reserved for future work. \cite{Ebiwonjumi_FNSUQ} observed changes in the nuclear data uncertainties within the FNS benchmarks due to temperature changes, and similar changes are possible within KRUSTY and S8ER. These studies will allow for UQ more representative of actual reactor operations, where intra- and inter-component temperature gradients could affect the propagated nuclear data uncertainties.

\section*{Acknowledgments}

This research made use of the resources of the High Performance Computing Center at Idaho National Laboratory, which is supported by the Office of Nuclear Energy of the U.S. Department of Energy and the Nuclear Science User Facilities under Contract No. DE-AC07-05ID14517. The primary author would like to thank the United States Nuclear Regulatory Commission for providing funding through the Nuclear Education Program Fellowship under Grant Award Number 31310022M0009. The primary author would like to thank J. Alex Nellis for his help in configuring OpenMC on Idaho National Laboratory’s HPC resources, and for  suggestions regarding nuclear datasets to examine within this work. Additionally, the primary author would like to thank Samuel Garcia for his help in providing clarifications about the OpenMC model of S8ER utilized within this work. 

\appendix

\section{Monte Carlo Uncertainty of Uncertainties Derivations}

For both methods, we define the propagated MC uncertainty-of-uncertainty $\sigma_{\sigma}$ as:

\begin{equation}
    \sigma_{\sigma} = \sqrt{\left( \frac{\partial \sigma}{\partial \delta} \right)^2 \sigma_{\delta}^2},
    \label{eq:base_uncertainty_of_uncertainty}
\end{equation}

where $\delta$ is the variance computed using Eqs. \ref{eq:sandwich_rule} or \ref{eq:rand_sample_variance}. The equation for the propagated nuclear data uncertainty as a function of $\delta$ is:

\begin{equation}
    \sigma = \sqrt{\delta},
\end{equation}

and its corresponding derivative with respect to $\delta$ is:

\begin{equation}
    \frac{\partial \sigma}{\partial \delta} = \frac{1}{2\sqrt{\delta}}.
\end{equation}

Plugging this result into Eq. \ref{eq:base_uncertainty_of_uncertainty} gives Eq. \ref{eq:final_uncertainty_uncertainty_general}. The primary challenge for finding the MC uncertainty-of-uncertainties is thus calculating $\sigma_{\delta}$.

\subsection{Direct Perturbation}
\label{sec:appendix_dp}

Using Eqs. \ref{eq:sens_coefficient_approx} and \ref{eq:base_uncertainty_of_uncertainty}, the MC uncertainty of $S_{y,x_g}$ is given by:

\begin{equation}
    \sigma_S = \sqrt{\left( \frac{\partial S}{\partial y_{g,+}} \right)^2 \sigma_{y_{g,+}}^2 + \left( \frac{\partial S}{\partial y_0} \right)^2 \sigma_{y_0}^2},
\end{equation}

where the sensitivity coefficient's subscripts have been dropped for simplicity. Evaluating the derivatives makes $\sigma_{S}$:

\begin{equation}
    \sigma_{MC} = \frac{1}{p y_0}\sqrt{\left( \frac{y_{g,+}}{y_0} \right)^2 \sigma_{y_{g,+}}^2 + \sigma_{y_0}^2}
\end{equation}

The sandwich rule in summation notation can be combined with Eq. \ref{eq:base_uncertainty_of_uncertainty} to give:

\begin{equation}
    \sigma_{\delta_y}^2 = \sum_g^n \left[ \left( \frac{\partial \delta_y}{\partial S_g} \right)^2 \sigma_{S_g}^2 + 2 \sum_{i>g} \frac{\partial \delta_y}{\partial S_i} \frac{\partial \delta_y}{\partial S_g} \text{cov}(S_i, S_g) \right].
    \label{eq:sandwich_variance_mc_start}
\end{equation}

The derivative with respect to a sensitivity coefficient is found to be:

\begin{equation}
    \frac{\partial \delta_y}{\partial S_g} = 2 \sum_j^n S_j C_{gj} = \Xi_g,
    \label{eq:sandwich_sens_derivative}
\end{equation}

where $C_{gi}$ denotes the covariance value from the nuclear data covariance matrix at indices $g$ and $i$. The covariance between two sensitivity coefficients is taken to be:

\begin{equation}
    \text{cov}(S_g, S_i) = E\left[ \Delta S_g \Delta S_i \right]
    \label{eq:sens_cov}
\end{equation}

Within Eq. \ref{eq:sens_cov}, $E$ denotes the expectation operator and $\Delta$ a small deviation in a generalized parameter. The deviations are approximated using a first-order Taylor series expansion as:

\begin{equation}
    \Delta S_g \approx \frac{\partial S_g}{\partial y_{+,g}} \Delta y_{+,g} + \frac{\partial S_g}{\partial y_0}\Delta y_{0}.
\end{equation}

The expectation of a deviation is equal to zero; however, the expectation of the square of a deviation is not necessarily zero. Exploiting this and assuming independence between the derivatives and deviations allows Eq \ref{eq:sens_cov} to be reduced to:

\begin{equation}
    E\left[ \Delta S_g \Delta S_i \right] = E \left[ \frac{\partial S_g}{\partial y_0} \frac{\partial S_i}{\partial y_0} (\Delta y_0)^2 \right].
\end{equation}

By stating $E[(\Delta y_0)^2] = \sigma^2_{y_0}$, and taking the relative perturbations of the input nuclear data as independent and equal, the previous equation becomes:

\begin{equation}
    \frac{y_{g,+} y_{i,+} \sigma_{y_0}^2}{(p y_0)^2},
\end{equation}

and combining this result with Eq. \ref{eq:sandwich_sens_derivative} in Eq. \ref{eq:sandwich_variance_mc_start} gives the form of $\sigma_{\delta_{y_k}}^2$ seen in Eq. \ref{eq:dp_sigma_delta}.

\subsection{Stochastic Sampling}

Since the stochastic sampling method was applied only to $k_\mathrm{eff}$ in this work, the general output $y$ is replaced here by $k$, with $k_i$ denoting the $k_\mathrm{eff}$ of the \textit{i}-th sample and $\delta_k$ the corresponding variance. Based upon Eq. \ref{eq:rand_sample_variance} and $\bar{k}$ being a function of $k_i$, we can define the $\sigma_{\delta}$ for the stochastic sampling method using \textit{n} samples as:

\begin{equation}
     \sigma_{\delta_k} = \sqrt{\sum_{i=1}^n \left( \frac{\partial \delta}{\partial k_i} \right)^2 \sigma_{k_i}^2}.
     \label{eq:stochastic_mc_start}
\end{equation}

We now need to find the general form of the derivative of $\delta_k$ with respect to a $k_{eff}$ sample. This is given by:

\begin{equation}
    \frac{\partial \delta_k}{\partial k_j} = \frac{\partial }{\partial k_j} \left[ \frac{1}{n-1} \sum_i^n (k_i - \bar{k})^2 \right],
\end{equation}
Where we use the subscript \textit{j} to avoid confusion with the index \textit{i} corresponding to the summation. Evaluating the derivative with respect to $k_j$ gives:

\begin{equation}
    \frac{\partial \delta_k}{\partial k_j} = \frac{2}{n-1} \sum_{i=1}^n (k_i - \bar{k}) \left( \delta_{ij} - \frac{1}{n}\right),
\end{equation}

where $\delta_{ij}$ is the Kronecker delta. By distributing the second term in parentheses and utilizing the definitions of $\delta_{ij}$ and $\bar{k}$, we get:

\begin{equation}
    \frac{\partial \delta_k}{\partial k_j} = \frac{2}{n-1}(k_j - \bar{k}).
\end{equation}

Inserting this result into Eq. \ref{eq:stochastic_mc_start} gives the final form of the uncertainty of $\delta_k$ for the stochastic sampling method:

\begin{equation}
    \sigma_{\delta} = \frac{2}{n-1}\sqrt{\sum_{j=1}^n (k_j - \bar{k})^2 \sigma_{k_j}^2}.
    \label{eq:random_sampling_uncertainty_of_uncertainty_final}
\end{equation}

If all simulations have approximately the same MC uncertainty, $\sigma_{k_j} \approx \sigma_{\mathrm{MC}}$, Eq.~\ref{eq:random_sampling_uncertainty_of_uncertainty_final} reduces to:

\begin{equation}
    \sigma_{\delta_k}^{\mathrm{MC}} \approx 2 \sigma_{\mathrm{MC}}\sqrt{\frac{\delta_k}{n-1}},
\end{equation}

and Eq.~\ref{eq:final_uncertainty_uncertainty_general} gives $\sigma_\sigma^{\mathrm{MC}} \approx \sigma_{\mathrm{MC}}/\sqrt{n-1}$. For the simulations in this work, $\sigma_{\mathrm{MC}}$ is approximately 2--3 pcm, so that $\sigma_\sigma^{\mathrm{MC}}$ is approximately 0.1 pcm. This is negligible compared with the finite-sample uncertainty given by Eq.~\ref{eq:ss_sampling_uncertainty}, which already includes this contribution.

\printcredits

\section*{Declaration of Generative AI Usage}

During the preparation of this work, the authors used Claude (Anthropic) in order to improve the wording and organization of the manuscript, and to assist with LaTeX formatting and with scripts used to compile and format the tabulated results. Generative AI (Claude, Anthropic, Microsoft Copilot) was additionally used to develop a portion of the Python scripts used for post-processing and data analysis. After using this tool, the authors reviewed and edited the content as needed and take full responsibility for the content of the published article. 

\section*{Data Availability Statement}

Data used in this work will be made available by the authors upon request.

\bibliographystyle{cas-model2-names}

\bibliography{corrected_bib}



\end{document}